\documentclass[10pt]{article}
\usepackage[T1]{fontenc}\usepackage{lmodern}
\usepackage[margin=2.2cm]{geometry}
\usepackage{xcolor}
\usepackage{tikz}\usetikzlibrary{positioning,arrows.meta}\usepackage{amssymb}
\usepackage{tabularx}
\usepackage{booktabs,longtable,graphicx,array,caption,amsmath,enumitem,hyperref,float}
\setlist{nosep,leftmargin=1.4em}
\newcommand{\head}{\toprule Model & Accuracy & Precision & Recall & F1 & FPR\\}

\expandafter\def\expandafter\UrlBreaks\expandafter{\UrlBreaks\do\-}
\begin{document}
\title{ENS-LLM-IDS: Ensembles of Large Language Models for Network Intrusion Detection}
\author{Mustafa Abdallah\\ School of Applied and Creative Computing\\ Purdue University, Indianapolis, Indiana, USA\\ \texttt{abdalla0@purdue.edu}}
\date{}
\maketitle
\begin{abstract}
Network attacks continue to grow in number and complexity, which calls for accurate and adaptable intrusion detection. Large language models (LLMs) can classify network flows from a short prompt and need little or no training data. However, the performance of a single LLM varies strongly with the model, the prompting mode and the chosen examples. In this work, we study whether ensemble learning can overcome this limitation. We therefore develop ENS-LLM-IDS, a framework that combines the decisions of several LLMs without retraining them. ENS-LLM-IDS uses five open-weight LLMs, namely Qwen2.5, Gemma4, Llama3.3, Qwen3.8 and Phi4, in zero-shot, few-shot and retrieval modes. It covers more than 20 ways of combining them, including voting, bagging, boosting, stacking and hybrids with classical models. We evaluate these methods on two public datasets, 5G-NIDD and IDS2025. The experiments show that stacking helps most when the single models are weak. For example, it raises zero-shot accuracy on 5G-NIDD from 0.513 to 0.834. In retrieval mode, no LLM-only ensemble is significantly better than the best single LLM. A random forest trained on the same labelled flows is also stronger than stacked LLMs in zero-shot and few-shot modes. The LLMs add value on attack types that are absent from all labelled data. Combining them with a random forest raises mean recall on such attacks from 0.55 to 0.69 on 5G-NIDD, with a false positive rate of 0.07. We release our source code to support further research.
\end{abstract}
\noindent\textbf{Keywords.} Intrusion detection, large language models, ensemble learning, network security, unseen attacks

\section{Introduction}
Intrusion detection systems (IDSs) are designed to identify unauthorized access, misuse and attacks on networked systems~\cite{mukherjee}. Such attacks may be launched by external adversaries or by insiders. An IDS observes the traffic of a network and raises an alert when it finds malicious behavior. Conventional IDS approaches often rely on the premise that malicious activity shows patterns that differ from normal behavior. Recent advances in artificial intelligence (AI) have driven the development of automated detectors that learn these patterns from data~\cite{buczak}. These detectors are now important for modern environments such as 5G networks and the Internet of Things (IoT). In these environments the volume of traffic is far beyond what a human analyst can inspect.

To automate threat detection, researchers have employed a wide range of AI techniques. These include deep neural networks~\cite{kim,tang,ferragdl}, tree-based and rule-based classifiers~\cite{ferrag} and ensemble learning algorithms~\cite{aburomman,tama}. Most of these methods learn a decision rule from a large set of labelled flows. Labelled traffic is costly to collect and must be refreshed as networks change. The resulting models may also raise many false alarms or miss real attacks~\cite{mijalkovic}. Both errors are serious. False alarms consume the time of security teams, while missed attacks leave the network exposed. Learned detectors are also open to adversaries who shape their traffic to avoid detection~\cite{apruzzese}. These limits motivate the search for detectors that need less labelled data and that generalize better.

Large language models (LLMs) offer a different route to this goal. An LLM is pretrained on a very large body of text and therefore carries broad knowledge about protocols and attacks. It can classify a network flow from a short textual description of its features. It can do so with no examples, with a few fixed examples~\cite{brown} or with examples retrieved for each flow~\cite{liu}. Recent studies have explored LLMs for intrusion detection through fine-tuning, embeddings and in-context learning~\cite{nwafor,zhang,adjewa}. Bui et al.\ compared prompting, retrieval augmented generation and fine-tuning with classical machine learning baselines~\cite{bui}. Other studies use LLMs to explain detection decisions or to act as agents that reason over the outputs of other classifiers~\cite{houssel,idsagent}. Performance in this line of work is commonly measured with accuracy, precision, recall and F1-score.

Despite this progress, a single LLM used with a single prompt remains a fragile detector. Its answers depend on the model, on the prompting mode and on the examples that appear in the prompt. Our own measurements show this clearly. Gemma4 has the lowest zero-shot accuracy among our five LLMs on both datasets. The same model has the highest accuracy in retrieval mode. A security team therefore cannot easily choose one model and one prompt in advance. An unsuitable choice may miss a large share of attacks or flood analysts with false alarms. Our results show both failures. In few-shot mode, the best single LLM misses 304 of 530 attacks on 5G-NIDD. On IDS2025 it raises false alarms on 117 of 500 benign flows. Either outcome weakens trust in the system. A missed attack leaves the network exposed, while frequent false alarms lead analysts to ignore real warnings. A method that combines several models can reduce the need to rely on one uncertain choice.

Ensemble learning is a natural response to this problem, since it combines several detectors into one decision. It has improved intrusion detection with classical and deep learning models~\cite{aburomman,tama,mahfouz}. Examples include ensembles of autoencoders for online detection~\cite{mirsky}, two-level ensemble frameworks~\cite{arreche} and our earlier framework, Ensemble-IDS~\cite{eids}. Our earlier benchmark, IDS-LLMBench, studied single LLMs for this task~\cite{bench}. However, the LLM studies that we reviewed focus mainly on one model at a time or on an agent built around one LLM. A broad comparison of ensemble techniques whose members are LLMs is still missing. It is also unclear whether such ensembles can compete with classical models that receive the same labelled data. This gap may restrict the adoption of LLMs in operational intrusion detection.

LLM ensembles also differ from classical ensembles in important ways. First, the base learners are pretrained and we do not retrain them. Methods such as boosting therefore cannot change how a member learns. Second, diversity can come from the model, from the prompting mode or from the examples in the prompt. It is not known which of these sources is most useful. Third, each additional member requires one more LLM call for every flow. The gain of an ensemble must therefore be weighed against its cost. These differences mean that findings on classical ensembles cannot simply be assumed to hold for LLMs.

This study seeks to bridge the identified gap by systematically evaluating a range of ensemble techniques for LLM-based network intrusion detection. We implement individual LLMs and classical models alongside both simple and advanced ensembles. We organize the work as a framework that we call ENS-LLM-IDS, which is shown in Figure~\ref{fig:frame}. The framework consists of the following steps.
\begin{itemize}
\item \textbf{Dataset preparation.} We import the 5G-NIDD~\cite{nidd} and IDS2025~\cite{ids2025} datasets. We clean the flow records and remove features that could reveal the label. We then build separate splits for examples, retrieval, validation and testing.
\item \textbf{Prompt construction.} Each flow is converted into a textual prompt. We use three modes, namely zero-shot, few-shot and retrieval.
\item \textbf{Individual models.} Five open-weight LLMs classify every flow in every mode. This gives up to 15 base classifiers for each dataset. We also train RF and $k$-nearest neighbors ($k$NN) models as classical references.
\item \textbf{Basic ensemble strategies.} We combine the LLM answers with fixed rules. These include several forms of voting and the any and all rules.
\item \textbf{Advanced ensemble techniques.} We apply bagging, boosting, stacking and blending, together with model selection, label-free fusion and hybrids with classical models.
\item \textbf{Model comparison and insights.} We compare all individual and ensemble models on the same test flows. We examine detection quality, runtime, statistical significance and behavior on unseen attacks.
\end{itemize}

Our study covers a diverse range of ensemble configurations over LLM base learners. These variations distinguish our work from earlier studies of single LLMs and of ensembles of classical models, as elaborated in Section~2.

Figure~\ref{fig:frame} highlights two design choices. The LLMs are never retrained, so all adaptation happens in the prompt and in the combiner. The classical models form a separate and optional branch. This lets us measure what the LLMs add by running the same combiner with and without them.

We chose five open-weight LLMs for three reasons. They are Qwen2.5 (72B), Llama3.3 (70B), Qwen3.8 (27B), Gemma4 (26B) and Phi4 (14B). First, their weights are public, so an operator can host them inside its own network. This matters because flow records can reveal sensitive details about users and services. Second, they come from four developers and span a wide range of sizes. An ensemble is only useful when its members make different errors, and this variety makes such differences more likely. It also lets us test whether a larger model is a better detector. Third, all five are served by the same platform, so they can be compared under the same settings. We leave closed commercial models outside the scope of this study.

Each LLM is run in three prompting modes that differ in how much labelled data they see. In zero-shot mode, the prompt holds only the task description and the new flow. The model must rely on its general knowledge of attacks, and no labelled traffic is needed. In few-shot mode, the prompt also holds a small fixed set of labelled flows. It has four benign flows and one flow of every attack type, and the same set is used for every new flow. In retrieval mode, the examples change with each new flow. The eight most similar flows are selected from a labelled pool of about 2,000 flows. Retrieval therefore gives the most relevant context but has the highest labelling cost. Comparing the three modes shows what each level of labelling effort buys. The modes also give a second source of diversity for the ensemble, in addition to the choice of model.

To assess the robustness of the framework, we use two datasets with different characteristics. The first is 5G-NIDD~\cite{nidd}, which was generated on a 5G wireless test network. It contains benign traffic and several kinds of denial of service (DoS) and port scanning attacks. It is therefore well suited to study detection in next-generation networks. The second is IDS2025~\cite{ids2025}, a flow-based benchmark with a different set of features and attack families. It includes DoS, port scanning, brute force, web, botnet and infiltration traffic. Using both datasets allows us to check whether a finding is specific to one environment.

We examine more than 20 combination methods on both datasets. For each method we compute a common set of metrics. We rank the methods by F1-score within each prompting mode, which makes strong and weak configurations easy to identify. We test pairwise differences with the exact McNemar test~\cite{mcnemar}, since all methods classify the same flows. We also record the response time of each LLM, because latency limits what can be deployed. Finally, we remove one attack type at a time from all labelled material and measure whether each method still detects it.

The chosen metrics give a balanced view of detection performance. They are also widely used in the intrusion detection literature~\cite{buczak,eids}. Accuracy measures overall correctness. Precision shows how many raised alerts are real attacks. Recall shows how many attacks are detected. The F1-score balances precision and recall. The false positive rate (FPR) shows the burden that false alarms place on analysts. Runtime analysis complements these measures by showing whether a configuration can keep up with real traffic.

The evaluation shows that the value of an LLM ensemble depends on the operating conditions. The gains are largest when the individual LLMs are weak. For example, stacking raises zero-shot accuracy on 5G-NIDD from 0.513 to 0.834. The gains become small when retrieval is used, because the single models are already accurate. In that mode, no LLM-only ensemble is significantly better than the best single LLM. The comparison with classical models also sets a clear limit. An RF trained only on the validation flows reaches an accuracy of 0.984 on 5G-NIDD and 0.941 on IDS2025. It outperforms stacked LLMs in zero-shot and few-shot modes. The clearest benefit of the LLMs appears on attack types that are absent from the labelled data. On 5G-NIDD, combining RF with a few-shot LLM majority raises mean recall on these attacks from 0.55 to 0.69, with a false positive rate of 0.07. LLM ensembles are therefore best viewed as a complement to classical detectors rather than a replacement for them. We report both the strengths and the limits, since both determine whether such systems can be deployed.

To support reproducibility, we release our prompts, data splits and code as an open-source implementation in a \href{https://github.com/MustafaAbdallah0/ENS-LLM-IDS-Ensembles-of-Large-Language-Models-for-Network-Intrusion-Detection}{public GitHub repository}.

\medskip\noindent\textbf{Summary of Key Contributions.} The core contributions of this paper are as follows.
\begin{enumerate}[leftmargin=*]
\item \textbf{In-depth comparison of ensemble approaches.} We carry out an extensive study of individual LLMs and of simple and advanced ensembles built from them for intrusion detection.
\item \textbf{Multi-metric evaluation.} We assess every method with accuracy, precision, recall, F1-score and FPR. We add runtime analysis and pairwise significance tests.
\item \textbf{Cross-dataset analysis.} We use two contrasting datasets, 5G-NIDD and IDS2025, to separate general findings from dataset-specific ones.
\item \textbf{Model effectiveness ranking.} We rank the individual and ensemble models in descending order of F1-score. This highlights their relative strengths and weaknesses.
\item \textbf{Comparison on equal labels and unseen attacks.} We give classical models the same labelled flows as our combiners. We also measure detection of attack types that are hidden from training.
\item \textbf{Advancing ensemble learning research for LLM-based IDS.} We study which kinds of diversity help LLM ensembles. Our findings give practical guidance on when such ensembles are worth their cost.
\end{enumerate}

The rest of the paper is organized as follows. Section~2 reviews related work and shows our contributions. Section~3 gives the background and problem statement. It also introduces the ensemble strategies used in this work. Section~4 describes the ENS-LLM-IDS framework and details its main steps, from prompt construction to the combination of model answers. Section~5 presents the foundations of the evaluation, including the datasets, models and metrics. Section~6 reports the results on both datasets and discusses the main insights. Section~7 concludes the paper.

\section{Related Work}
\begin{table}[H]\centering\footnotesize
\caption{Comparison between our work and prior studies.}\label{tab:rel}
\renewcommand{\arraystretch}{1.15}
\begin{tabularx}{\textwidth}{>{\raggedright\arraybackslash}p{2.7cm}>{\raggedright\arraybackslash}p{2.8cm}>{\raggedright\arraybackslash}p{3.4cm}>{\raggedright\arraybackslash}p{2.6cm}>{\raggedright\arraybackslash}X}\toprule
Study & Dataset(s) & Method & Base models & Difference from our focus\\\midrule
Thockchom et al.~\cite{thockchom} & KDD'99, UNSW-NB15, CIC-IDS-2017 & SGD-based ensemble & GNB, LR, DT & No LLMs\\
Alotaibi and Ilyas~\cite{alotaibi} & TON-IoT & Stacking, voting & RF, $k$NN, DT, LR & No LLMs\\
Lazzarini et al.~\cite{lazzarini} & CIC-IDS-2017, ToN-IoT & Stacking & Deep networks & No LLMs\\
Ensemble-IDS~\cite{eids} & SIMARGL2021, CIC-IDS-2017 & Bagging, boosting, stacking, blending, voting & Classical ML & No LLMs\\
Nwafor et al.~\cite{nwafor} & CIC-IoT-2023 & Fine-tuning, embeddings & GPT models & No LLM ensemble\\
Adjewa et al.~\cite{adjewa} & CSE-CIC-IDS2018 & Fine-tuning, clustering & BERT & Single encoder model\\
IDS-Agent~\cite{idsagent} & ACI-IoT'23, CIC-IoT'23 & LLM agent & Classical ML and one core LLM & LLM aggregates ML models\\
Fern\'andez Saura et al.~\cite{saura} & CIC-IDS-2017 & Alert re-evaluation with retrieval & Federated MLP and one LLM at a time & No combination of LLMs\\
IDS-LLMBench~\cite{bench} & IDS2025 & Zero-shot, few-shot, retrieval & Single LLMs & Individual models are the focus\\
\textbf{Our work} & 5G-NIDD, IDS2025 & Voting, bagging, boosting, stacking, blending, selection, hybrids & Five LLMs, with RF and $k$NN & Binary task only\\\bottomrule
\end{tabularx}\end{table}
\subsection{Overview of Prior Approaches}
\textbf{Ensemble learning for intrusion detection.} Ensemble methods have a long history in intrusion detection. Surveys and mapping studies review bagging, boosting, stacking and voting across many benchmarks~\cite{aburomman,tama}. Thockchom et al.\ combined Gaussian Naive Bayes, logistic regression and a decision tree with a stochastic gradient descent ensemble~\cite{thockchom}. Alotaibi and Ilyas applied stacking and voting to Internet of Things traffic~\cite{alotaibi}. Lazzarini et al.\ stacked deep neural, convolutional, recurrent and long short-term memory networks~\cite{lazzarini}. Mahfouz et al.\ used majority voting on a new attack dataset~\cite{mahfouz}. Kitsune uses an ensemble of autoencoders for online detection without labelled attacks~\cite{mirsky}. Our earlier work proposed a two-level ensemble framework~\cite{arreche} and then Ensemble-IDS, which compared a broad set of ensemble techniques~\cite{eids}. The members of all these ensembles are machine learning models trained on the target traffic.

\textbf{LLMs as intrusion detectors.} A second line of work uses an LLM to classify traffic. Nwafor et al.\ studied fine-tuning and embedding similarity on CIC-IoT-2023~\cite{nwafor}. Their fine-tuned model did not match gradient boosting or RF, while the embedding approach came close. Zhang et al.\ used in-context learning for automatic network intrusion detection~\cite{zhang}. Adjewa et al.\ fine-tuned a reduced BERT encoder on CSE-CIC-IDS2018 and clustered unknown attacks with a Gaussian mixture model~\cite{adjewa}. Bui et al.\ compared prompting, retrieval augmented generation and fine-tuning on proprietary data from a commercial deployment~\cite{bui}. Our benchmark IDS-LLMBench compared many LLMs and three prompting modes on IDS2025~\cite{bench}. These studies mainly ask how well one LLM performs for network intrusion detection.

\textbf{LLMs that work with other detectors.} A third line places an LLM beside other models. IDS-Agent lets an LLM call several machine learning classifiers, retrieve knowledge and then aggregate their outputs~\cite{idsagent}. It was evaluated on ACI-IoT'23 and CIC-IoT'23 and compared with majority voting over the classifiers. Fern\'andez Saura et al.\ use an LLM to re-evaluate low-confidence alerts from a federated detector on CIC-IDS-2017~\cite{saura}. Their results show that added threat intelligence can recover an attack class that one participant never saw. CSLID uses GPT-2 only offline, to create training data for a tree ensemble~\cite{cslid}. In these designs the LLM supports or coordinates other models. It is not one of several LLM members that are combined.

\textbf{Surveys, explanation and benchmarks.} Yang et al.\ survey how LLMs can serve as processors, detectors, explainers and controllers in network intrusion detection~\cite{yang}. They name reliability, computational cost and privacy as open challenges. Houssel et al.\ study LLMs for explainable network intrusion detection~\cite{houssel}. CTIBench measures the ability of LLMs on cyber threat intelligence tasks~\cite{ctibench}. It addresses a related but different problem.

\subsection{Our Contributions}
We treat LLMs themselves as the base learners of an ensemble. We compare a broad set of combination methods on their outputs across three prompting modes and two datasets. We also give classical models the same labelled flows, which most ensemble rankings do not require. Finally, we measure behavior on attack types that are absent from all labelled data. Table~\ref{tab:rel} shows how our work differs from related studies.

Two patterns stand out in Table~\ref{tab:rel}. The ensemble studies combine classical or deep learning models that are trained on the target traffic. The LLM studies mostly evaluate one LLM at a time, even when other models assist it. Our work sits between these two lines. It combines several untrained LLMs and tests them against classical models on the same flows. The main trade-off of our scope is that we study only the binary task.

\section{Background and Problem Statement}
This section presents the background of the study. It describes the attack categories, the role of intrusion detection systems, the limits of single models and the reasons for using ensembles.

\subsection{Categories of Network Intrusions}
Network intrusions can be described with the MITRE ATT\&CK framework~\cite{mitre}. It gives a common taxonomy of adversarial tactics and techniques. Table~\ref{tab:mitre} lists the traffic categories in our two datasets.

The two datasets cover different parts of this taxonomy. The attacks in 5G-NIDD are floods, slow-rate DoS and port scans. These mostly show up in traffic volume, timing and connection state. IDS2025 adds brute force, web attacks, botnet traffic and infiltration. Some of these depend on what the packets carry and are harder to see in flow statistics. Using both datasets therefore tests whether a finding holds beyond one family of attacks.
\begin{table}[H]\centering\small
\caption{Traffic categories in the two datasets and the closest MITRE ATT\&CK entries.}\label{tab:mitre}
\begin{tabularx}{\textwidth}{p{3.6cm}p{2.3cm}X}\toprule
Category & MITRE ID & Description\\\midrule
Benign (normal) & None & Legitimate network activity.\\
DoS and DDoS floods & T1498 & The attacker overwhelms a target with traffic from one or many sources. 5G-NIDD includes HTTP, UDP, SYN and ICMP floods.\\
Slow-rate DoS & T1499 & The attacker holds server resources with slow or incomplete requests.\\
Port scanning & T1046 & Reconnaissance that finds open ports and services. 5G-NIDD includes SYN, TCP connect and UDP scans.\\
Brute force & T1110 & Repeated guessing of login credentials.\\
Web attack & T1190 & Exploitation of a weakness in a public web application.\\
Botnet & T1584.005 & Compromised devices that are controlled remotely.\\
Infiltration & TA0001 & The attacker gains unauthorized access to an internal computer, for example through a malicious file.\\\bottomrule
\end{tabularx}\end{table}
We study the binary task of separating benign traffic from attacks. The categories are still important. Section~\ref{sec:data} shows how many flows of each category the datasets contain. In Section~\ref{sec:unseen}, we hide selected attack types one at a time and report which attacks are missed.

\subsection{Intrusion Detection Systems}
An IDS is a primary line of defense against unauthorized access. Signature-based systems match traffic against known patterns. They are precise but cannot match patterns that are not yet written. Anomaly-based systems learn normal behavior and flag departures from it. They can notice new activity but may raise many false alarms. Learning-based systems are trained on labelled flows and classify new ones~\cite{buczak}. Most learning-based systems do not inspect the content of each packet. They work on flow records instead. A flow is a group of packets that share the same source and destination addresses, ports and protocol within a time window. A flow record is a short summary of that group. It stores features such as duration, packet counts, byte counts and packet rates. This summary is compact and remains available when the packet content is encrypted. In this paper, each flow record is one sample that must be labelled as benign or attack.

\subsection{Limitations of Individual Models}
Each individual model has its own weakness. Decision trees are easy to interpret but may overfit. The $k$NN method is simple but sensitive to feature scaling and noise. RF is robust on tabular data but depends on the attack types present in its training set. All of these models need labelled traffic from the target network.

LLMs reduce the need for training data but add new weaknesses. In zero-shot mode a model relies only on its general knowledge. In our experiments several models then label almost every 5G-NIDD flow as benign. In few-shot mode the answer depends on which examples are shown. Retrieval mode is far more accurate but again needs a pool of labelled flows. LLM answers may also be unparsable, and each answer costs far more time than a tree-based prediction.

\subsection{Need for Ensemble Learning}
Ensemble learning combines several models into one decision. The individual models are called base learners. The main idea is that different models often make different mistakes~\cite{aburomman,tama}. Suppose that three LLMs label a flow as an attack and two label it as benign. A majority vote reports an attack. The vote is correct if the flow is malicious, even though two members were wrong. Combining models can also reduce the variance of the decision, so the result depends less on the weaknesses of one model.

This idea is attractive for LLM-based intrusion detection. The best model may change with the dataset, the prompting mode and the type of attack. An analyst may not know in advance which model to trust. In our setting, we can create diversity in several ways. We can use different LLMs, different prompting modes and different sets of few-shot examples. We can also add classical models, which learn from the data in another way.

The benefit is not automatic. If most members make the same mistake, a vote will repeat it. A learned combiner can do better, since it learns how much to trust each member. However, it needs labelled data. Ensembles also cost more, because each flow must be classified several times. For these reasons, we compare each ensemble with the best single model. We also give classical models the same labelled flows. Section~\ref{sec:diversity} examines which sources of diversity help in practice.

\subsection{Key Ensemble Strategies}
An ensemble needs two things. It needs base learners that differ and a rule that combines them. The most widely used strategies are bagging, boosting, stacking and blending. We also use voting, selection and label-free fusion. Finally, we build hybrid and cascade designs that mix LLMs with classical models. Each family is explained below. Section~\ref{sec:methods} lists the variants that we test.

\textbf{Bagging.} Bagging is short for bootstrap aggregating. It creates several versions of the training data by sampling with replacement. One model is trained on each version. Their predictions are then combined, usually by majority voting. Bagging mainly reduces variance. A random forest is a well-known example, since it combines many decision trees. We do not train the LLMs. In our setting, the different versions are different random sets of few-shot examples in the prompt.

\textbf{Boosting.} Boosting builds the ensemble in sequence. Each new learner focuses on the samples that the earlier ones got wrong. Those samples receive larger weights. The final decision is a weighted vote of all learners. We cannot retrain the LLMs on their mistakes. We therefore use AdaBoost~\cite{ada} to select and weight the answers that the LLMs have already given.

\textbf{Stacking.} Stacking has two levels. Several different base learners first make their own predictions. A second model, called a meta-learner, then reads these predictions and makes the final decision~\cite{wolpert}. It can learn that one model is reliable for attacks while another raises many false alarms.

\textbf{Blending.} Blending is closely related to stacking. The meta-learner is fitted on a separate holdout set. Classical stacking instead uses cross-validation to create its training inputs. Our LLMs need no training, so we fit the meta-learner directly on the validation split. Our stacking is therefore a form of blending, and we report the two under one name.

\textbf{Voting.} Voting combines the answers with a fixed rule. In majority voting, the label with most votes wins. In weighted voting, stronger models have more influence. The any rule and the all rule are two extreme cases. The first favors the detection of attacks and the second favors few false alarms.

\textbf{Selection.} Selection uses only part of the pool. A static method picks one team of models for all flows~\cite{caruana}. A dynamic method picks a model separately for each flow. Both avoid letting weak models pull down the decision.

\textbf{Label-free fusion.} Labels are often expensive in security. The Dawid--Skene method estimates how reliable each model is from the pattern of agreement between models~\cite{ds}. It then combines the answers with these estimates and needs no labels.

\textbf{Hybrid designs.} A hybrid combines models that learn in different ways. In our case, these are LLMs, RF and $k$NN. All of them judge every flow. A meta-learner then reads their answers together and makes the final decision. For example, RF may call a flow benign while most LLMs call it an attack. The meta-learner has learned from labelled flows how far to trust each side.

\textbf{Cascade designs.} A cascade uses the models one after another. A fast first stage decides the flows on which it is confident and passes the rest to a second stage. In our cascade, RF decides a flow when it gives a probability of at least 0.9 to either class. The majority vote of the LLMs decides the remaining flows. This can save many slow LLM calls.

\subsection{Problem Statement}
Let $x$ be the feature vector of a network flow and $y\in\{0,1\}$ its label, where 1 denotes an attack. We have $M$ base classifiers. Each one is a pair of an LLM and a prompting mode. Classifier $j$ returns a label and a confidence $c_j(x)\in[0,1]$. The confidence is a number that the LLM writes in its answer, next to the label. The system message asks for a value between 0 and 1. It expresses how sure the model says it is about its own label. For example, a confidence of 0.9 means that the model claims to be very sure. It is not a calibrated probability, so it does not mean that the label is correct 90\% of the time. In our runs, most values are close to 0.9 for both correct and wrong answers. If an answer has a label but no confidence, we set the value to 0.7. We keep every value of a readable answer at 0.05 or higher, so that the label is never lost. We combine the label and the confidence into one signed score
\begin{equation}
s_j(x)=\begin{cases}+c_j(x) & \text{if the label is attack,}\\ -c_j(x) & \text{if the label is benign,}\\ 0 & \text{if the answer cannot be read.}\end{cases}
\end{equation}
The goal is to find a function $g$ such that $\hat{y}=g(s_1(x),\dots,s_M(x))$ detects attacks with few false alarms. A fixed rule defines $g$ without any labels. A learned combiner fits $g$ on a labelled validation set. The classical hybrid adds the outputs of $k$NN and RF to the input of $g$.

\section{Framework}
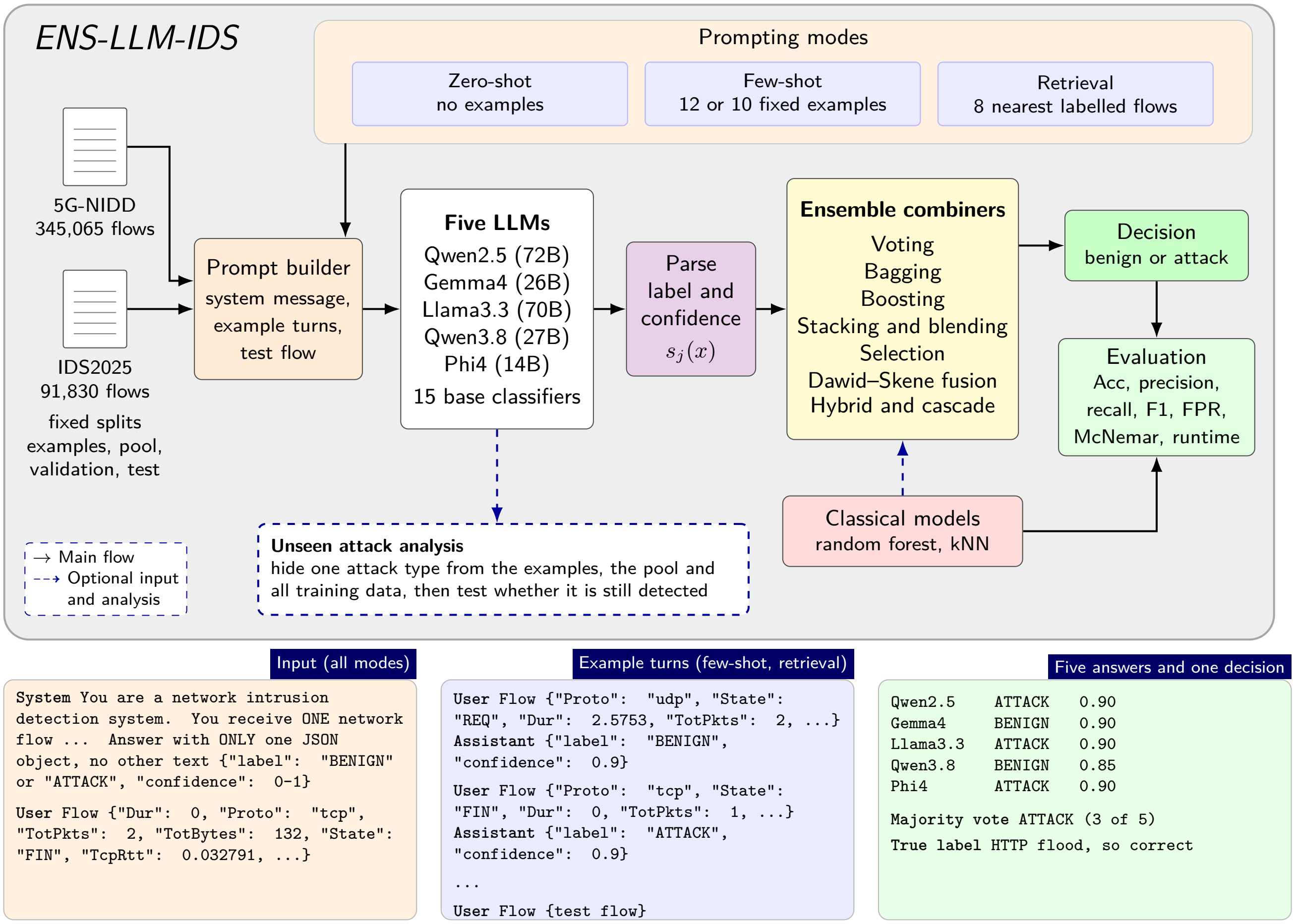
\begin{figure}[H]\centering
\resizebox{\linewidth}{!}{%
\begin{tikzpicture}[font=\sffamily\fontsize{9}{11}\selectfont, >=Latex,
  panel/.style={draw=gray!70, thick, rounded corners=10pt, fill=gray!13},
  tool/.style={draw=blue!30, rounded corners=2pt, fill=blue!8, font=\sffamily\fontsize{8}{9.5}\selectfont, align=center, minimum height=9mm, inner sep=2pt},
  pbox/.style={draw=black!70, rounded corners=3pt, align=center, inner sep=4pt},
  tab/.style={fill=blue!40!black, text=white, font=\sffamily\fontsize{7}{8.5}\selectfont, inner sep=2.5pt, anchor=south east},
  ex/.style={draw=gray!55, rounded corners=4pt, inner sep=5pt, anchor=north west},
  icon/.style={draw=black!70, fill=white, minimum width=0.9cm, minimum height=1.1cm, rounded corners=1pt},
  arr/.style={-{Latex[length=2.2mm]}, thick},
  darr/.style={-{Latex[length=2.2mm]}, thick, dashed, blue!60!black}]
\node[panel, minimum width=18cm, minimum height=9cm, anchor=south west] (P) at (0,0) {};
\node[font=\sffamily\fontsize{14}{17}\selectfont, anchor=north west] at (0.3,8.85) {\textit{ENS-LLM-IDS}};
\node[draw=gray!45, rounded corners=6pt, fill=orange!12, minimum width=13.3cm, minimum height=1.75cm, anchor=north west] (S) at (4.4,8.8) {};
\node[anchor=north] at (S.north) {Prompting modes};
\node[tool, minimum width=3.9cm] at (6.9,7.75) {Zero-shot\\no examples};
\node[tool, minimum width=3.9cm] at (11.05,7.75) {Few-shot\\12 or 10 fixed examples};
\node[tool, minimum width=3.9cm] at (15.2,7.75) {Retrieval\\8 nearest labelled flows};
\node[icon] (d1) at (1.3,7.0) {};
\foreach \y in {6.65,6.8,6.95,7.1,7.25} \draw[gray] (1.0,\y)--(1.6,\y);
\node[font=\sffamily\fontsize{8}{9.5}\selectfont, align=center, anchor=north] at (1.3,6.4) {5G-NIDD\\345,065 flows};
\node[icon] (d2) at (1.3,4.7) {};
\foreach \y in {4.35,4.5,4.65,4.8,4.95} \draw[gray] (1.0,\y)--(1.6,\y);
\node[font=\sffamily\fontsize{8}{9.5}\selectfont, align=center, anchor=north] at (1.3,4.1) {IDS2025\\91,830 flows\\[3pt]fixed splits\\examples, pool,\\validation, test};
\node[pbox, fill=orange!16, text width=2.1cm, minimum height=2.0cm] (pb) at (3.9,4.7) {Prompt builder\\[1pt]\fontsize{8}{9.5}\selectfont system message, example turns, test flow};
\node[pbox, fill=white, text width=2.45cm, minimum height=3.4cm, font=\sffamily\fontsize{8}{10}\selectfont] (llm) at (7.0,4.7) {\fontsize{9}{11}\selectfont\textbf{Five LLMs}\\[2pt]Qwen2.5 (72B)\\Gemma4 (26B)\\Llama3.3 (70B)\\Qwen3.8 (27B)\\Phi4 (14B)\\[3pt]15 base classifiers};
\node[pbox, fill=violet!18, text width=1.55cm, minimum height=1.9cm] (parse) at (9.75,4.7) {Parse\\label and confidence\\[2pt]$s_j(x)$};
\node[pbox, fill=yellow!22, text width=3.0cm, minimum height=3.7cm, font=\sffamily\fontsize{8}{10}\selectfont] (comb) at (12.75,4.7) {\fontsize{9}{11}\selectfont\textbf{Ensemble combiners}\\[3pt]Voting\\Bagging\\Boosting\\Stacking and blending\\Selection\\Dawid--Skene fusion\\Hybrid and cascade};
\node[pbox, fill=green!22, minimum width=2.6cm, minimum height=1.0cm] (dec) at (16.35,5.6) {Decision\\[-1pt]\fontsize{8}{9.5}\selectfont benign or attack};
\node[pbox, fill=green!12, text width=2.5cm, minimum height=1.6cm] (score) at (16.35,3.45) {Evaluation\\[-1pt]\fontsize{8}{9.5}\selectfont Acc, precision, recall, F1, FPR, McNemar, runtime};
\node[pbox, fill=red!14, minimum width=3.4cm, minimum height=1.0cm] (base) at (12.75,1.55) {Classical models\\[-1pt]\fontsize{8}{9.5}\selectfont random forest, kNN};
\draw[arr] (d1.east) -- ++(0.6,0) |- ([yshift=4mm]pb.west);
\draw[arr] (d2.east) -- (pb.west);
\draw[arr] (4.85,7.05) -- (4.85,0 |- pb.north);
\draw[arr] (pb.east) -- (llm.west);
\draw[arr] (llm.east) -- (parse.west);
\draw[arr] (parse.east) -- (comb.west);
\draw[arr] (comb.east |- dec) -- (dec.west);
\draw[arr] (dec.south) -- (score.north);
\draw[darr] (base.north) -- (comb.south);
\draw[arr] (base.east) -| (score.south);
\node[draw=blue!60!black, dashed, thick, rounded corners=3pt, fill=white, text width=6.6cm, align=left, font=\sffamily\fontsize{7.5}{9}\selectfont, inner xsep=5pt, inner ysep=6pt, anchor=south west] (an) at (3.6,0.35) {\textbf{Unseen attack analysis}\\hide one attack type from the examples, the pool and all training data, then test whether it is still detected};
\draw[darr] (llm.south) -- (llm.south |- an.north);
\node[align=left, font=\sffamily\fontsize{7}{8.5}\selectfont, anchor=south west, draw=blue!60!black, dashed, rounded corners=2pt, inner sep=3pt, fill=white] at (0.3,0.35) {\textcolor{black}{$\rightarrow$}\ Main flow\\\textcolor{blue!60!black}{$\dashrightarrow$}\ Optional input\\\phantom{$\dashrightarrow$}\ and analysis};
\node[ex, fill=orange!12] (e1) at (0,-0.55) {\begin{minipage}[t][3.05cm]{5.5cm}\raggedright\ttfamily\fontsize{7}{8.5}\selectfont \textbf{System} You are a network intrusion detection system. You receive ONE network flow \ldots{} Answer with ONLY one JSON object, no other text \{"label": "BENIGN" or "ATTACK", "confidence": 0--1\}\\[4pt]\textbf{User} Flow \{"Dur": 0, "Proto": "tcp", "TotPkts": 2, "TotBytes": 132, "State": "FIN", "TcpRtt": 0.032791, \ldots\}\end{minipage}};
\node[tab] at (e1.north east) {Input (all modes)};
\node[ex, fill=blue!8] (e2) at (6.2,-0.55) {\begin{minipage}[t][3.05cm]{5.5cm}\raggedright\ttfamily\fontsize{7}{8.5}\selectfont \textbf{User} Flow \{"Proto": "udp", "State": "REQ", "Dur": 2.5753, "TotPkts": 2, \ldots\}\\\textbf{Assistant} \{"label": "BENIGN", "confidence": 0.9\}\\[3pt]\textbf{User} Flow \{"Proto": "tcp", "State": "FIN", "Dur": 0, "TotPkts": 1, \ldots\}\\\textbf{Assistant} \{"label": "ATTACK", "confidence": 0.9\}\\[3pt]\ldots\\[3pt]\textbf{User} Flow \{test flow\}\end{minipage}};
\node[tab] at (e2.north east) {Example turns (few-shot, retrieval)};
\node[ex, fill=green!10] (e3) at (12.4,-0.55) {\begin{minipage}[t][3.05cm]{5.5cm}\ttfamily\fontsize{7}{8.5}\selectfont
\begin{tabular}{@{}lll@{}}Qwen2.5 & ATTACK & 0.90\\Gemma4 & BENIGN & 0.90\\Llama3.3 & ATTACK & 0.90\\Qwen3.8 & BENIGN & 0.85\\Phi4 & ATTACK & 0.90\end{tabular}\\[5pt]
\textbf{Majority vote} ATTACK (3 of 5)\\[2pt]\textbf{True label} HTTP flood, so correct\end{minipage}};
\node[tab] at (e3.north east) {Five answers and one decision};
\end{tikzpicture}}
\caption{Overview of the ENS-LLM-IDS framework. \textbf{Top} shows the pipeline. Each flow is placed in a prompt, answered by five LLMs in three prompting modes and combined into one decision. The dashed lines mark the optional input from classical models and the unseen attack analysis. \textbf{Bottom} shows a real 5G-NIDD flow answered in few-shot mode. We chose a flow on which the five LLMs disagree. Only some of the 33 features and 12 examples are shown.}\label{fig:frame}
\end{figure}

This section describes ENS-LLM-IDS, our ensemble framework for LLM-based intrusion detection, and details its main steps. Figure~\ref{fig:frame} gives an overview. It has an upper part that shows the pipeline and a lower part that follows one real flow through it.

\textbf{Pipeline.} The upper part is read from left to right. The inputs are the flow records of 5G-NIDD and IDS2025. Each dataset is divided into few-shot examples, a retrieval pool, a validation split and a test split. The prompt builder turns a flow record into a system message, optional example turns and the flow to be classified. The prompting mode decides which examples are added. Zero-shot adds none. Few-shot adds a fixed set of 12 examples for 5G-NIDD and 10 for IDS2025. Retrieval adds the 8 labelled flows in the pool that are nearest to the new flow. Five LLMs answer each prompt. The five models and three modes give 15 base classifiers. Each answer is then parsed into a label and a confidence, which form the signed score $s_j(x)$. The ensemble combiners merge these scores into one decision, benign or attack. The decisions are evaluated with the detection metrics, the McNemar test and the runtime.

\textbf{Additional paths.} The dashed lines mark parts that are not on the main path. Random forest and $k$NN serve as baselines. Their outputs can also enter the combiner, as in the hybrid and cascade methods. The unseen attack analysis hides one attack type from all labelled data. It then tests whether the framework still detects that type.

\textbf{Worked example.} The lower part shows a 5G-NIDD flow in few-shot mode. The first panel gives the system message and the features of the flow. The second panel shows how labelled examples appear as earlier turns of the conversation. The third panel lists the five answers. Three LLMs call the flow an attack and two call it benign. The majority vote therefore reports an attack. This is correct, since the flow belongs to an HTTP flood. We chose this flow because the models disagree, so it shows how a combiner resolves a conflict. It does not show typical accuracy, which is reported in Section~\ref{sec:results}.

\subsection{Data Preparation}
\textbf{5G-NIDD.} We remove the label columns and features that reflect the position of a row in the capture. These include row indices, sequence numbers and offsets. We also remove TCP base sequence numbers, hop-count fields and VLAN identifiers. Five more columns repeat the flow duration and are dropped. We then delete exact duplicates over the remaining 33 features. This step matters most for the port scans, which contain many identical flows.

\textbf{IDS2025.} We follow the protocol of IDS-LLMBench~\cite{bench} and use 37 flow features. The source port is excluded because it is chosen at random by the client. Infinite and missing values are set to zero.

\textbf{Splits.} Each dataset is divided into the few-shot examples, a retrieval pool, a validation split and a test split. The test split is close to balanced between benign and attack flows. Rare attack types are guaranteed a minimum number of flows. The few-shot set holds four benign flows and one flow of every attack type.

\subsection{Network Flow Features}
We use all the listed features and apply no further feature selection. This keeps the LLM prompts and the classical models on equal ground. Tables~\ref{tab:fn} and~\ref{tab:fi} describe the features.

Table~\ref{tab:fn} shows that the 5G-NIDD records combine volume counts, rates, loss measures and TCP set-up times. Several fields are categorical, such as protocol and connection state. These carry information that an LLM can relate to its knowledge of network protocols. Table~\ref{tab:fi} shows that the IDS2025 records are richer in statistics of packet sizes and inter-arrival times. They also include TCP flag counts and the destination port. The two feature sets differ in names and units, so each dataset has its own prompt wording.
\begin{table}[H]\centering\small
\caption{The 33 features used for 5G-NIDD (Argus flow records).}\label{tab:fn}
\begin{tabularx}{\textwidth}{>{\raggedright\arraybackslash}X>{\raggedright\arraybackslash}p{6cm}}\toprule
Features & Explanation\\\midrule
Dur, TcpRtt, SynAck, AckDat & Flow duration and TCP set-up times\\
Proto, State, Cause & Protocol, connection state and reason for the flow record\\
sTos, dTos, sDSb, dDSb & Type of service and differentiated services fields in each direction\\
TotPkts, SrcPkts, DstPkts & Packet counts, total and per direction\\
TotBytes, SrcBytes, DstBytes & Byte counts, total and per direction\\
sMeanPktSz, dMeanPktSz & Mean packet size in each direction\\
Load, SrcLoad, DstLoad & Bits per second\\
Rate, SrcRate, DstRate & Packets per second\\
Loss, SrcLoss, DstLoss, pLoss & Lost or retransmitted packets and their percentage\\
SrcGap, DstGap & Bytes missing from the observed stream\\
SrcWin, DstWin & TCP window sizes\\\bottomrule
\end{tabularx}\end{table}
\begin{table}[H]\centering\small
\caption{The 37 features used for IDS2025 (CICFlowMeter records).}\label{tab:fi}
\begin{tabularx}{\textwidth}{>{\raggedright\arraybackslash}X>{\raggedright\arraybackslash}p{6cm}}\toprule
Features & Explanation\\\midrule
Destination Port, Protocol, Flow Duration & Target service, protocol and duration\\
Total Fwd and Backward Packets, Total Length of Fwd and Bwd Packets & Volume in each direction\\
Fwd and Bwd Packet Length Max and Mean, Packet Length Mean and Std, Average Packet Size & Packet size statistics\\
Flow Bytes/s, Flow Packets/s, Down/Up Ratio & Rates and direction ratio\\
Flow IAT Mean, Std and Max, Fwd and Bwd IAT Mean & Inter-arrival times\\
FIN, SYN, RST, PSH, ACK and URG Flag Count, Fwd PSH Flags & TCP flags\\
Fwd and Bwd Header Length, min\_seg\_size\_forward, act\_data\_pkt\_fwd & Header and segment properties\\
Init\_Win\_bytes forward and backward & Initial TCP window sizes\\
Active Mean, Idle Mean & Activity and idle periods\\\bottomrule
\end{tabularx}\end{table}

\subsection{Dataset Overview}\label{sec:data}
Table~\ref{tab:ov} compares the two datasets. Table~\ref{tab:d5} gives the class distribution of 5G-NIDD after removing duplicates. Table~\ref{tab:di} gives the composition of the IDS2025 splits.

Table~\ref{tab:ov} shows that the datasets differ in size, flow tool and number of attack types. This makes them a useful pair for checking generality. Table~\ref{tab:d5} shows a strong class imbalance in 5G-NIDD. HTTP flood and slow-rate DoS together form about 61\% of the flows. The three scan types together form only about 0.11\%. The raw capture holds 56,001 scan flows but only 367 distinct ones. Without removing duplicates, identical scans would appear in both the pool and the test set. Table~\ref{tab:di} shows that normal traffic, DoS and port scans dominate the IDS2025 splits. Infiltration has only eight test flows. Results for such rare types should be read with caution.
\begin{table}[H]\centering\small
\caption{Overview of the two datasets.}\label{tab:ov}
\begin{tabular}{lcccc}\toprule Dataset & Flows & Features used & Attack types & Flow tool\\\midrule
5G-NIDD & 345,065 (from 1,215,890) & 33 & 8 & Argus\\
IDS2025 & 91,830 & 37 (of 79) & 6 & CICFlowMeter\\\bottomrule\end{tabular}\end{table}
\begin{table}[H]\centering\small
\caption{Class distribution of 5G-NIDD after removing duplicate flows.}\label{tab:d5}
\begin{tabular}{lrr@{\hspace{2em}}lrr}\toprule Class & Flows & Share (\%) & Class & Flows & Share (\%)\\\midrule
HTTP flood & 136,149 & 39.46 & SYN flood & 8,368 & 2.43\\
Benign & 84,159 & 24.39 & ICMP flood & 611 & 0.18\\
Slow-rate DoS & 72,939 & 21.14 & TCP connect scan & 205 & 0.06\\
UDP flood & 42,472 & 12.31 & SYN scan & 97 & 0.03\\
 & & & UDP scan & 65 & 0.02\\\bottomrule\end{tabular}\end{table}
\begin{table}[H]\centering\small
\caption{Class composition of the IDS2025 splits.}\label{tab:di}
\begin{tabular}{lrrrr}\toprule Class & Examples & Pool & Validation & Test\\\midrule
Normal & 4 & 1,000 & 150 & 500\\ DoS/DDoS & 1 & 397 & 60 & 199\\ Port scan & 1 & 387 & 58 & 194\\ Brute force & 1 & 155 & 23 & 78\\ Web attack & 1 & 31 & 5 & 16\\ Botnet ARES & 1 & 29 & 4 & 14\\ Infiltration & 1 & 10 & 3 & 8\\\bottomrule\end{tabular}\end{table}

\subsection{Prompt Construction and Base Learners}
Each flow is written as a list of feature names and values in JSON form. A system message asks the model to answer with a label and a confidence between 0 and 1. In few-shot and retrieval modes, labelled flows are given as earlier turns of the conversation. Retrieval selects the eight pool flows closest to the new flow. Closeness is the Euclidean distance after a logarithmic transform and standardisation. The nearest example is placed last. Appendix~\ref{app:prompt} gives the prompts.

The five LLMs differ in size and origin. They are Qwen2.5 (72B)~\cite{qwen25}, Gemma4 (26B), Llama3.3 (70B)~\cite{llama3}, Qwen3.8 (27B) and Phi4~\cite{phi4}. We chose open-weight models so that an operator could host them privately.

Figure~\ref{fig:prompt} shows a real few-shot prompt for 5G-NIDD and the reply of one model. The prompt is a short conversation. The system message states the task and the required answer format. Each labelled example appears as a user turn followed by an assistant turn that gives the true label. The last user turn holds the flow to be classified. A zero-shot prompt contains only the system message and this last turn. A retrieval prompt has the same form as the few-shot prompt, but its examples are the 8 nearest labelled flows.
\begin{figure}[H]\centering
\fbox{\begin{minipage}{0.96\linewidth}\ttfamily\footnotesize\raggedright\setlength{\parindent}{0pt}
\textbf{[system]} You are a network intrusion detection system. You receive ONE network flow described by Argus flow features (durations and round-trip times are in seconds; sizes in bytes). Decide whether the flow is BENIGN or an ATTACK (for example DoS/DDoS, port scan, brute force, web attack, botnet, infiltration). Answer with ONLY one JSON object, no other text: \{"label": "BENIGN" or "ATTACK", "confidence": a number between 0 and 1\}\par\smallskip
\textbf{[user]} Flow: \{"Dur": 2.5753, "Proto": "udp", "TotPkts": 2, "TotBytes": 84, "State": "REQ", \ldots\}\par\smallskip
\textbf{[assistant]} \{"label": "BENIGN", "confidence": 0.9\}\par\smallskip
\textbf{[user]} Flow: \{"Dur": 0, "Proto": "tcp", "TotPkts": 1, "TotBytes": 66, "State": "FIN", \ldots\}\par\smallskip
\textbf{[assistant]} \{"label": "ATTACK", "confidence": 0.9\}\par\smallskip
\textit{\ldots{} the other ten examples follow in the same way \ldots}\par\smallskip
\textbf{[user]} Flow: \{"Dur": 0, "Proto": "tcp", "sTos": 0, "dTos": 0, "sDSb": "cs0", "dDSb": "cs0", "Cause": "Status", "TotPkts": 2, "SrcPkts": 1, "DstPkts": 1, "TotBytes": 132, "SrcBytes": 66, "DstBytes": 66, "sMeanPktSz": 66, "dMeanPktSz": 66, "Load": 0, "SrcLoad": 0, "DstLoad": 0, "Loss": 0, "SrcLoss": 0, "DstLoss": 0, "pLoss": 0, "SrcGap": 0, "DstGap": 0, "Rate": 0, "SrcRate": 0, "DstRate": 0, "State": "FIN", "SrcWin": 62848, "DstWin": 64768, "TcpRtt": 0.032791, "SynAck": 0.001994, "AckDat": 0.030797\}\par\smallskip
\hrule\smallskip
\textbf{[reply of Qwen2.5]} \{"label": "ATTACK", "confidence": 0.9\}\par
\end{minipage}}
\caption{A real few-shot prompt for a 5G-NIDD flow and the reply of Qwen2.5. Two of the 12 examples are shown, with only some of their features. The test flow is shown in full. It belongs to an HTTP flood.}\label{fig:prompt}
\end{figure}

\subsection{Basic Ensemble Strategies}\label{sec:methods}
These methods combine the answers with a fixed rule. Each LLM answer counts as a vote for attack or benign. An answer that cannot be read counts as neither.
\begin{itemize}
\item \textbf{Majority voting.} Each model casts one vote. A flow is flagged if the attack votes outnumber the benign votes.
\item \textbf{Top-$k$ voting.} Only the $k$ models with the highest validation accuracy vote. We use $k=3$, and also $k=5$ and $k=7$ when all 15 base classifiers are pooled.
\item \textbf{Weighted F1 voting.} Each vote is weighted by the F1-score of the model on the validation split.
\item \textbf{Log-odds voting.} Each vote is weighted by the log-odds of the validation accuracy. A model that is no better than chance receives no weight.
\item \textbf{Soft (confidence) voting.} Each vote is weighted by the confidence that the model states in its answer.
\item \textbf{Any rule.} A flow is flagged if at least one model flags it. This favors recall.
\item \textbf{All rule.} A flow is flagged only if every model flags it. This favors a low false positive rate.
\end{itemize}

\subsection{Advanced Ensemble Methods}
These methods use labelled data, repeated prompting or models from other families.
\begin{itemize}
\item \textbf{Bagging over few-shot examples.} We run few-shot prompting with three random draws of the examples. A majority vote combines the three runs of each model.
\item \textbf{Voting across prompting modes.} For each model, we take a majority vote over its zero-shot, few-shot and retrieval answers.
\item \textbf{Boosting.} AdaBoost~\cite{ada} runs for 20 rounds. In each round it picks the model with the lowest weighted error and raises the weight of the flows that this model got wrong.
\item \textbf{Stacking and blending.} We test eight meta-learners~\cite{wolpert}. They are logistic regression, a decision tree, RF, gradient boosting, a support vector machine, $k$NN, naive Bayes and a small neural network. Each reads the signed confidences of the base classifiers.
\item \textbf{Greedy selection.} Models are added to a team one at a time for 15 rounds~\cite{caruana}. A strong model may be chosen more than once.
\item \textbf{Dynamic selection.} For each test flow, we find the 30 validation flows that received the most similar answers. The model that was most accurate on them makes the decision.
\item \textbf{Dawid--Skene fusion.} The reliability of each model is estimated without labels~\cite{ds}. The answers are then combined with these estimates.
\item \textbf{Hybrid.} A logistic regression meta-learner reads the outputs of the LLMs, $k$NN and RF.
\item \textbf{Control without LLMs.} The same meta-learner reads only $k$NN and RF. The gap between the hybrid and the control shows what the LLMs add.
\item \textbf{Cascade.} RF decides a flow when its probability is at least 0.9 for either class. The LLM majority decides the remaining flows.
\end{itemize}

We also study rules for attack types that have no labelled example. These rules flag a flow if either RF or a group of LLMs flags it. The group can be a majority, at least two models, either of two models or both of them. A further rule, called novelty routing, sends flows that look unlike the labelled pool to the LLMs and leaves the rest to RF.

\subsection{Model Development and Training}
The pipeline has three stages. First, every LLM classifies the validation and test flows, and the raw answers are stored. Second, all combiners are fitted on the validation answers only. Third, the fitted combiners are applied once to the test answers. Because the answers are stored, new combiners can be studied without new LLM calls. The LLMs are never trained or fine-tuned. Only the combiners learn, using 311 labelled validation flows for 5G-NIDD and 303 for IDS2025. The Dawid--Skene method is the one exception to the second stage. It needs no labels and works directly on the answers for the test flows.

\subsection{Evaluation Metrics and Model Selection}
The best single model and the model weights are chosen on the validation split. Meta-learner settings are fixed in advance and are not tuned on test data. Settings are listed in Appendix~\ref{app:cfg}. The metrics are defined in Section~\ref{sec:metrics}. Choosing on the validation split reflects real use, where the test traffic is not known in advance. In the results, we rank methods by F1-score and compare each one with the best single model using the McNemar test.

\section{Experimental Foundation}
We now evaluate ensembles of LLMs for network intrusion detection. Our evaluation answers six research questions.
\begin{enumerate}
\item Which single LLM and prompting mode works best on each dataset?
\item Which ensemble method works best in each prompting mode?
\item What do the methods cost at inference time?
\item Which kind of diversity helps the ensemble?
\item Can ensembles detect attack types that they have never seen?
\item What do LLM ensembles add over classical models that use the same labels?
\end{enumerate}

\subsection{Datasets}
We use two public datasets of network flows. Each flow is labelled as benign or as an attack, so the task is binary.

\textbf{5G-NIDD}~\cite{nidd} was captured on a 5G test network. We keep 33 flow features. We remove columns that could reveal the label through the capture order, such as position indices and TCP sequence numbers. We also remove duplicated duration columns and exact duplicate flows. This leaves 345,065 of the 1,215,890 flows.

\textbf{IDS2025}~\cite{ids2025} is a flow-based intrusion detection benchmark. We reuse the 37 features and the splits of IDS-LLMBench~\cite{bench}.

Table~\ref{tab:data} shows how each dataset is split. Each split has a separate role. The few-shot examples appear in the prompt. The retrieval pool supplies the nearest labelled flows. The validation split is used to fit the ensembles. The test split is used only for the final comparison.

Table~\ref{tab:data} also shows the labelling cost of each approach. A few-shot prompt needs only 10 or 12 labelled flows. Fitting a combiner needs about 300 more. Retrieval needs a pool of about 2,000 labelled flows. The pool is therefore six to seven times larger than the validation split. This difference matters when retrieval is compared with a model that learns from the validation flows alone.

\begin{table}[H]\centering\small
\caption{Dataset splits. The pool supplies neighbour examples and trains the classical reference models. The validation split fits all combiners.}\label{tab:data}
\begin{tabular}{lcccccc}\toprule
Dataset & Features & Few-shot examples & Retrieval pool & Validation & Test (benign/attack) & Attack types\\\midrule
5G-NIDD & 33 & 12 & 2,037 & 311 & 1,030 (500/530) & 8\\
IDS2025 & 37 & 10 & 2,009 & 303 & 1,009 (500/509) & 6\\\bottomrule
\end{tabular}\end{table}

\subsection{Base Learners and Prompting Modes}
Our base learners are five open-weight LLMs served through Purdue GenAI Studio. They are Qwen2.5 (72B), Gemma4 (26B), Llama3.3 (70B), Qwen3.8 (27B) and Phi4. Each LLM classifies every flow in three modes.
\begin{itemize}
\item \textbf{Zero-shot.} The prompt holds only the system message and the flow to be classified. The model sees no labelled traffic from the network. It must rely on the general knowledge that it gained during its own training. This mode needs no labels, so it can be used on the first day of a deployment. Its weakness is that the model does not know what normal traffic looks like in this network.
\item \textbf{Few-shot.} The prompt also holds a small set of labelled flows before the new flow. There are four benign flows and one flow of every attack type, which gives 12 examples for 5G-NIDD and 10 for IDS2025. The same examples are used for every test flow. They show the model the format of the data and a few typical cases. The labelling cost is very low, but a handful of examples cannot cover all traffic.
\item \textbf{Retrieval.} The examples are chosen separately for each new flow. The eight most similar flows are taken from a labelled pool of about 2,000 flows. Similarity is measured by the distance between the numerical feature values. The model can therefore compare the new flow with closely related cases. This mode needs the most labelled data. It also depends on the pool containing flows that resemble the new one.
\end{itemize}
None of the three modes trains or changes the model. Only the content of the prompt differs. For example, a new flow is judged without any example in zero-shot mode, next to the same 12 flows in few-shot mode and next to its eight closest neighbours in retrieval mode for 5G-NIDD. Five models and three modes give 15 base classifiers for each dataset. Some answers cannot be read as a label. Such an answer counts as an error for a single model. In an ensemble it counts as an abstention. This happened twice on 5G-NIDD and once on IDS2025.

\subsection{Baselines and Ensemble Methods}
We group the methods into categories, following Ensemble-IDS~\cite{eids}. Appendix~\ref{app:cfg} lists all settings. The settings in that appendix are mostly library defaults. We did this on purpose. The validation splits are small, so heavy tuning would likely fit noise.

\textbf{No ensemble.} These methods use one model. They tell us whether combining models is worth the extra cost. They serve as the reference point for every ensemble.
\begin{itemize}
\item \textbf{Best single LLM.} We pick the base classifier with the highest validation accuracy.
\item \textbf{Classical models.} We use random forest (RF)~\cite{breiman} and $k$-nearest neighbours ($k$NN) trained on the flow features.
\end{itemize}

\textbf{Simple aggregators.} These methods combine the LLM answers with a fixed rule.
\begin{itemize}
\item \textbf{Voting.} We test majority, top-$k$, F1-weighted, log-odds-weighted and confidence voting.
\item \textbf{Any and all rules.} The ``any'' rule flags a flow if one model flags it. The ``all'' rule needs every model to agree. For example, if one of five models calls a flow an attack, the any rule raises an alert but the all rule does not.
\end{itemize}

\textbf{Learned combiners.} These methods learn from labels how much to trust each model.
\begin{itemize}
\item \textbf{Stacking.} A small second model reads the LLM answers and makes the final decision~\cite{wolpert}. It is fitted on the validation split. We do not train the LLMs, so stacking and blending are the same here.
\item \textbf{Boosting.} AdaBoost~\cite{ada} treats each LLM answer as a weak learner.
\item \textbf{Selection.} Greedy selection builds a small team of models~\cite{caruana}. Dynamic selection picks a model separately for each flow.
\item \textbf{Label-free fusion.} The Dawid--Skene method~\cite{ds} estimates the reliability of each model from their agreement. In simple terms, it makes a first guess of each true label from the answers of all models, trusts more the models that match these guesses and repeats both steps until the result is stable.
\end{itemize}

\textbf{Diversity and hybrid methods.} These methods test where extra information can come from.
\begin{itemize}
\item \textbf{Bagging.} We draw the few-shot examples three times at random and take a majority vote.
\item \textbf{Hybrid.} A second model reads the answers of the LLMs, $k$NN and RF.
\item \textbf{Control.} The same second model reads only $k$NN and RF. The gap between hybrid and control shows what the LLMs add.
\item \textbf{Cascade.} RF decides the easy flows and the LLMs decide the rest.
\end{itemize}

\subsection{Computational Environment}
The LLMs were queried through the programming interface of Purdue GenAI Studio with temperature 0 and a fixed seed. The service is shared, so we do not control its hardware or load. The combiners and classical models were implemented in Python with scikit-learn and run on CPU.

\subsection{Evaluation Metrics}\label{sec:metrics}
We report accuracy, precision, recall, F1 and false positive rate (FPR). The attack class is the positive class. Let TP, TN, FP and FN be the numbers of true positives, true negatives, false positives and false negatives.
\begin{align}
\text{Accuracy}&=\frac{TP+TN}{TP+TN+FP+FN} & \text{Precision}&=\frac{TP}{TP+FP} & \text{Recall}&=\frac{TP}{TP+FN}\\
\text{F1}&=\frac{2TP}{2TP+FP+FN} & \text{FPR}&=\frac{FP}{FP+TN}
\end{align}
Recall is the fraction of attacks that are detected. FPR is the fraction of benign flows that are wrongly flagged. We also report inference time.

We test statistical significance with the exact McNemar test~\cite{mcnemar}. This test compares two methods on the same flows. It counts the flows that only one of the two methods gets right. We adjust for multiple comparisons with the Holm method~\cite{holm}. There are 90 comparisons for each dataset.

\section{Results}\label{sec:results}
\subsection{Single Models}
\begin{table}[H]\centering\small
\caption{Individual models on 5G-NIDD. Models are ranked by F1 within each group. Bold marks the best value in each column within each block. Precision and FPR are compared only among methods whose F1 is at least half of the best F1 in the block.}\label{tab:sn}
\vspace{-1mm}
\begin{tabular}{lccccc}\head \midrule\multicolumn{6}{l}{\textit{Zero-shot}}\\
Qwen2.5 (72B) & \textbf{0.513} & \textbf{0.583} & \textbf{0.185} & \textbf{0.281} & \textbf{0.140} \\
Llama3.3 (70B) & 0.323 & 0.213 & 0.117 & 0.151 & 0.458 \\
Phi4 & 0.503 & 0.655 & 0.072 & 0.129 & 0.040 \\
Qwen3.8 (27B) & 0.469 & 0.130 & 0.006 & 0.011 & 0.040 \\
Gemma4 (26B) & 0.450 & 0.050 & 0.004 & 0.007 & 0.076 \\
\midrule\multicolumn{6}{l}{\textit{Few-shot}}\\
Qwen2.5 (72B) & \textbf{0.665} & 0.846 & 0.426 & \textbf{0.567} & 0.082 \\
Gemma4 (26B) & 0.581 & 0.610 & \textbf{0.513} & 0.557 & 0.348 \\
Phi4 & 0.651 & \textbf{0.877} & 0.375 & 0.526 & \textbf{0.056} \\
Llama3.3 (70B) & 0.624 & 0.776 & 0.379 & 0.510 & 0.116 \\
Qwen3.8 (27B) & 0.583 & 0.749 & 0.287 & 0.415 & 0.102 \\
\midrule\multicolumn{6}{l}{\textit{Retrieval}}\\
Gemma4 (26B) & \textbf{0.988} & 0.981 & \textbf{0.996} & \textbf{0.989} & 0.020 \\
Qwen2.5 (72B) & 0.984 & \textbf{0.987} & 0.983 & 0.985 & \textbf{0.014} \\
Llama3.3 (70B) & 0.979 & 0.983 & 0.975 & 0.979 & 0.018 \\
Phi4 & 0.976 & 0.967 & 0.987 & 0.977 & 0.036 \\
Qwen3.8 (27B) & 0.888 & 0.979 & 0.800 & 0.881 & 0.018 \\
\midrule\multicolumn{6}{l}{\textit{Classical reference models}}\\
RF, all labelled data & \textbf{0.998} & \textbf{0.998} & 0.998 & \textbf{0.998} & \textbf{0.002} \\
RF, retrieval pool & \textbf{0.998} & 0.996 & \textbf{1.000} & \textbf{0.998} & 0.004 \\
kNN ($k=1$), pool & 0.988 & 0.980 & 0.998 & 0.989 & 0.022 \\
kNN ($k=8$), pool & 0.977 & 0.974 & 0.981 & 0.977 & 0.028 \\
RF, validation flows only & 0.984 & 0.971 & \textbf{1.000} & 0.985 & 0.032 \\
Decision tree, validation flows only & 0.955 & 0.953 & 0.960 & 0.957 & 0.050 \\
\bottomrule\end{tabular}\end{table}
\noindent\textbf{Results on 5G-NIDD:} Table~\ref{tab:sn} reports the individual models on 5G-NIDD. The results differ sharply between the three prompting modes, so we discuss them in turn.

\textbf{Zero-shot.} No model works well without examples. Qwen2.5 gives the best accuracy of 0.513 and the best recall of 0.185. Calling every flow benign would already give an accuracy of 0.485, so this is only a small gain. Gemma4 and Qwen3.8 find fewer than 1\% of the attacks. Llama3.3 finds 11.7\% of them but also raises false alarms on 45.8\% of the benign flows. A low false positive rate is therefore not a sign of quality here, since a model that rarely raises an alert also has one. This suggests that general knowledge of attacks is not enough to read these flow records.

\textbf{Few-shot.} Twelve labelled examples raise the recall of every model. The best accuracy rises to 0.665 with Qwen2.5. However, no model finds more than 51.3\% of the attacks. The models also make different trade-offs. Phi4 has the highest precision of 0.877 and the lowest false positive rate of 0.056. Gemma4 has the highest recall of 0.513, but its false positive rate is 0.348. These differences are one reason to study whether an ensemble can combine their strengths.

\textbf{Retrieval.} Using the most similar labelled flows changes the picture completely. Four of the five models exceed 0.97 accuracy. Gemma4 is the best with an accuracy of 0.988 and a recall of 0.996, although it was last in zero-shot mode. Qwen2.5 has the highest precision of 0.987 and the lowest false positive rate of 0.014. Qwen3.8 is the exception. Its accuracy is 0.888 because it misses one attack in five.

\textbf{Classical reference models.} The RF trained on the retrieval pool reaches an accuracy of 0.998, which is above every LLM. A simple nearest neighbour model with $k=1$ reaches 0.988, the same as the best LLM. The retrieval results should therefore not be read as evidence that LLMs are better than classical models. An RF trained on only the 311 validation flows also reaches 0.984.

\begin{table}[H]\centering\small
\caption{Individual models on IDS2025. Models are ranked by F1 within each group. The last row is an RF trained only on the 303 validation flows. Bold marks the best value in each column within each block. Precision and FPR are compared only among methods whose F1 is at least half of the best F1 in the block.}\label{tab:si}
\begin{tabular}{lccccc}\head \midrule\multicolumn{6}{l}{\textit{Zero-shot}}\\
Qwen2.5 (72B) & \textbf{0.795} & \textbf{0.827} & \textbf{0.750} & \textbf{0.787} & \textbf{0.160} \\
Phi4 & 0.732 & 0.752 & 0.701 & 0.726 & 0.236 \\
Qwen3.8 (27B) & 0.645 & 0.667 & 0.593 & 0.628 & 0.302 \\
Llama3.3 (70B) & 0.600 & 0.691 & 0.373 & 0.485 & 0.170 \\
Gemma4 (26B) & 0.582 & 0.774 & 0.242 & 0.368 & 0.072 \\
\midrule\multicolumn{6}{l}{\textit{Few-shot}}\\
Qwen2.5 (72B) & \textbf{0.839} & \textbf{0.799} & 0.912 & \textbf{0.851} & \textbf{0.234} \\
Llama3.3 (70B) & 0.803 & 0.731 & \textbf{0.963} & 0.831 & 0.360 \\
Phi4 & 0.718 & 0.673 & 0.857 & 0.754 & 0.424 \\
Gemma4 (26B) & 0.734 & 0.746 & 0.717 & 0.731 & 0.248 \\
Qwen3.8 (27B) & 0.686 & 0.688 & 0.690 & 0.689 & 0.318 \\
\midrule\multicolumn{6}{l}{\textit{Retrieval}}\\
Gemma4 (26B) & \textbf{0.966} & 0.970 & \textbf{0.963} & \textbf{0.966} & 0.030 \\
Qwen2.5 (72B) & 0.963 & \textbf{0.974} & 0.953 & 0.963 & \textbf{0.026} \\
Llama3.3 (70B) & 0.960 & 0.963 & 0.959 & 0.961 & 0.038 \\
Qwen3.8 (27B) & 0.959 & 0.962 & 0.957 & 0.960 & 0.038 \\
Phi4 & 0.941 & 0.923 & \textbf{0.963} & 0.942 & 0.082 \\
\midrule\multicolumn{6}{l}{\textit{Classical reference models}}\\
RF, all labelled data & \textbf{0.988} & \textbf{0.986} & \textbf{0.990} & \textbf{0.988} & \textbf{0.014} \\
RF, retrieval pool & 0.969 & 0.984 & 0.955 & 0.969 & 0.016 \\
kNN ($k=1$), pool & 0.957 & 0.960 & 0.955 & 0.958 & 0.040 \\
kNN ($k=8$), pool & 0.935 & 0.944 & 0.925 & 0.935 & 0.056 \\
\midrule\multicolumn{6}{l}{\textit{Equal-label control}}\\ RF (303 validation flows) & 0.941 & 0.939 & 0.943 & 0.941 & 0.062\\\bottomrule\end{tabular}\end{table}
\noindent\textbf{Results on IDS2025:} Table~\ref{tab:si} reports the individual models on IDS2025. We again discuss the three prompting modes in turn.

\textbf{Zero-shot.} The models do much better here than on 5G-NIDD. Qwen2.5 is the best with an accuracy of 0.795, a recall of 0.750 and a false positive rate of 0.160. Phi4 follows with an accuracy of 0.732. Gemma4 is the most cautious model. It has the lowest false positive rate of 0.072, but it finds only 24.2\% of the attacks.

\textbf{Few-shot.} Ten labelled examples raise the recall of every model. Llama3.3 finds 96.3\% of the attacks and Qwen2.5 finds 91.2\%. The cost is more false alarms, since the false positive rate also rises for all five models. It reaches 0.360 for Llama3.3 and 0.424 for Phi4. Qwen2.5 keeps the best balance with an accuracy of 0.839. Phi4 is the only model whose accuracy falls compared with zero-shot.

\textbf{Retrieval.} All five models reach an accuracy between 0.941 and 0.966, so the choice of model matters much less. Gemma4 is the best with an accuracy of 0.966. Qwen2.5 has the highest precision of 0.974 and the lowest false positive rate of 0.026. Phi4 is last, mainly because its false positive rate of 0.082 is higher than the others.

\textbf{Classical reference models.} The RF trained on all labelled data is the best with an accuracy of 0.988. The RF trained on the retrieval pool reaches 0.969, which is close to the best LLM. The nearest neighbour model with $k=1$ reaches 0.957. An RF trained on only the 303 validation flows reaches 0.941.

\noindent\textbf{Main insights:} We now turn to the insights that are common to Tables~\ref{tab:sn} and~\ref{tab:si}.

\textbf{Retrieval is clearly the strongest mode.} It gives the best LLM accuracy on both datasets. For example, Gemma4 reaches 0.988 on 5G-NIDD and 0.966 on IDS2025. The interpretation is that similar labelled flows give the model a direct point of comparison.

\textbf{The examples matter more than the model size.} Moving from zero-shot to retrieval changes accuracy far more than changing the model within retrieval mode. Gemma4 (26B) is smaller than three of the other models, yet it is the best in retrieval mode on both datasets. The insight is that the examples in the prompt matter far more than the size of the LLM.

\textbf{The datasets lead to different errors.} IDS2025 is much easier than 5G-NIDD without retrieval. In few-shot mode, the models mainly miss attacks on 5G-NIDD. On IDS2025, most of them raise many false alarms and miss fewer attacks.

\textbf{Classical models are very strong.} The RF trained on all labelled data is above every single LLM on both datasets. An RF trained on only about 300 labelled flows also remains well above zero-shot and few-shot LLMs. We return to this point in Section~\ref{sec:classical}.

\subsection{Ensemble Results on 5G-NIDD}
{\small
\begin{longtable}{lccccc}
\caption{Ensemble methods on 5G-NIDD. Methods are grouped by mode and ranked by F1. Bold marks the best value in each column within each block. Precision and FPR are compared only among methods whose F1 is at least half of the best F1 in the block.}\label{tab:en}\\ \head\endfirsthead
\head\endhead \bottomrule\endfoot
\midrule\multicolumn{6}{l}{\textit{Zero-shot}}\\*
kNN+RF control$^{\dagger}$ & \textbf{0.998} & 0.996 & \textbf{1.000} & \textbf{0.998} & 0.004 \\
Hybrid LLMs+kNN+RF$^{\dagger}$ & 0.997 & 0.994 & \textbf{1.000} & 0.997 & 0.006 \\
RF then LLM cascade$^{\dagger}$ & 0.989 & \textbf{1.000} & 0.979 & 0.990 & \textbf{0.000} \\
Random forest stacking$^{\dagger}$ & 0.834 & 0.851 & 0.821 & 0.836 & 0.152 \\
Gradient boosting stacking$^{\dagger}$ & 0.832 & 0.873 & 0.789 & 0.829 & 0.122 \\
Decision tree stacking$^{\dagger}$ & 0.828 & 0.876 & 0.775 & 0.823 & 0.116 \\
kNN stacking$^{\dagger}$ & 0.814 & 0.821 & 0.815 & 0.818 & 0.188 \\
MLP stacking$^{\dagger}$ & 0.713 & 0.656 & 0.928 & 0.769 & 0.516 \\
SVM stacking$^{\dagger}$ & 0.745 & 0.720 & 0.825 & 0.769 & 0.340 \\
Logistic stacking$^{\dagger}$ & 0.698 & 0.643 & 0.930 & 0.760 & 0.548 \\
Naive Bayes stacking$^{\dagger}$ & 0.674 & 0.632 & 0.877 & 0.735 & 0.542 \\
Dynamic selection$^{\dagger}$ & 0.592 & 0.840 & 0.257 & 0.393 & 0.052 \\
Any rule$^{\ddagger}$ & 0.420 & 0.417 & 0.319 & 0.361 & 0.472 \\
Best single LLM & 0.513 & 0.583 & 0.185 & 0.281 & 0.140 \\
Greedy selection & 0.513 & 0.583 & 0.185 & 0.281 & 0.140 \\
AdaBoost & 0.513 & 0.583 & 0.185 & 0.281 & 0.140 \\
Dawid--Skene$^{\ddagger}$ & 0.465 & 0.370 & 0.057 & 0.098 & 0.102 \\
Top-3 vote$^{\ddagger}$ & 0.469 & 0.130 & 0.006 & 0.011 & 0.040 \\
Weighted F1 vote$^{\ddagger}$ & 0.425 & 0.044 & 0.006 & 0.010 & 0.130 \\
Majority vote$^{\ddagger}$ & 0.447 & 0.024 & 0.002 & 0.003 & 0.082 \\
Soft (confidence) vote$^{\ddagger}$ & 0.447 & 0.024 & 0.002 & 0.003 & 0.082 \\
Log-odds vote & 0.485 & 0.000 & 0.000 & 0.000 & 0.000 \\
All rule & 0.485 & 0.000 & 0.000 & 0.000 & 0.000 \\
\midrule\multicolumn{6}{l}{\textit{Few-shot}}\\*
kNN+RF control$^{\dagger}$ & \textbf{0.998} & \textbf{0.996} & \textbf{1.000} & \textbf{0.998} & \textbf{0.004} \\
Hybrid LLMs+kNN+RF$^{\dagger}$ & 0.997 & 0.994 & \textbf{1.000} & 0.997 & 0.006 \\
RF then LLM cascade$^{\dagger}$ & 0.989 & 0.989 & 0.991 & 0.990 & 0.012 \\
Decision tree stacking$^{\dagger}$ & 0.817 & 0.829 & 0.811 & 0.820 & 0.178 \\
Random forest stacking$^{\dagger}$ & 0.807 & 0.823 & 0.796 & 0.809 & 0.182 \\
Gradient boosting stacking$^{\dagger}$ & 0.803 & 0.859 & 0.738 & 0.794 & 0.128 \\
kNN stacking$^{\dagger}$ & 0.767 & 0.861 & 0.653 & 0.742 & 0.112 \\
Any rule$^{\ddagger}$ & 0.603 & 0.620 & 0.591 & 0.605 & 0.384 \\
MLP stacking & 0.671 & 0.840 & 0.445 & 0.582 & 0.090 \\
Naive Bayes stacking & 0.650 & 0.767 & 0.460 & 0.575 & 0.148 \\
Dynamic selection & 0.661 & 0.813 & 0.443 & 0.574 & 0.108 \\
Logistic stacking & 0.664 & 0.836 & 0.432 & 0.570 & 0.090 \\
Best single LLM & 0.665 & 0.846 & 0.426 & 0.567 & 0.082 \\
Greedy selection & 0.665 & 0.846 & 0.426 & 0.567 & 0.082 \\
AdaBoost & 0.665 & 0.846 & 0.426 & 0.567 & 0.082 \\
SVM stacking & 0.665 & 0.846 & 0.426 & 0.567 & 0.082 \\
Dawid--Skene$^{\ddagger}$ & 0.645 & 0.820 & 0.396 & 0.534 & 0.092 \\
Majority vote & 0.646 & 0.834 & 0.389 & 0.530 & 0.082 \\
Weighted F1 vote & 0.646 & 0.834 & 0.389 & 0.530 & 0.082 \\
Soft (confidence) vote & 0.646 & 0.834 & 0.389 & 0.530 & 0.082 \\
Log-odds vote$^{\ddagger}$ & 0.639 & 0.819 & 0.383 & 0.522 & 0.090 \\
Top-3 vote$^{\ddagger}$ & 0.635 & 0.818 & 0.374 & 0.513 & 0.088 \\
All rule$^{\ddagger}$ & 0.586 & 0.847 & 0.240 & 0.374 & 0.046 \\
\midrule\multicolumn{6}{l}{\textit{Retrieval}}\\*
kNN+RF control$^{\dagger}$ & \textbf{0.998} & \textbf{0.996} & \textbf{1.000} & \textbf{0.998} & \textbf{0.004} \\
RF then LLM cascade & 0.994 & 0.989 & \textbf{1.000} & 0.994 & 0.012 \\
Hybrid LLMs+kNN+RF & 0.990 & 0.983 & 0.998 & 0.991 & 0.018 \\
Dynamic selection & 0.990 & 0.985 & 0.996 & 0.991 & 0.016 \\
Decision tree stacking & 0.989 & 0.985 & 0.994 & 0.990 & 0.016 \\
Gradient boosting stacking & 0.989 & 0.985 & 0.994 & 0.990 & 0.016 \\
Random forest stacking & 0.987 & 0.983 & 0.992 & 0.988 & 0.018 \\
Majority vote & 0.987 & 0.985 & 0.991 & 0.988 & 0.016 \\
Weighted F1 vote & 0.987 & 0.985 & 0.991 & 0.988 & 0.016 \\
Log-odds vote & 0.987 & 0.985 & 0.991 & 0.988 & 0.016 \\
Soft (confidence) vote & 0.987 & 0.985 & 0.991 & 0.988 & 0.016 \\
Dawid--Skene & 0.987 & 0.985 & 0.991 & 0.988 & 0.016 \\
SVM stacking & 0.987 & 0.985 & 0.991 & 0.988 & 0.016 \\
Naive Bayes stacking & 0.987 & 0.985 & 0.991 & 0.988 & 0.016 \\
Logistic stacking & 0.986 & 0.983 & 0.991 & 0.987 & 0.018 \\
kNN stacking & 0.986 & 0.983 & 0.991 & 0.987 & 0.018 \\
Top-3 vote & 0.985 & 0.983 & 0.989 & 0.986 & 0.018 \\
MLP stacking & 0.985 & 0.983 & 0.989 & 0.986 & 0.018 \\
Best single LLM & 0.984 & 0.987 & 0.983 & 0.985 & 0.014 \\
Greedy selection & 0.984 & 0.987 & 0.983 & 0.985 & 0.014 \\
AdaBoost & 0.984 & 0.987 & 0.983 & 0.985 & 0.014 \\
Any rule & 0.979 & 0.964 & 0.996 & 0.980 & 0.040 \\
All rule$^{\ddagger}$ & 0.883 & 0.986 & 0.785 & 0.874 & 0.012 \\
\midrule\multicolumn{6}{l}{\textit{All 15 runs}}\\*
kNN+RF control$^{\dagger}$ & \textbf{0.998} & \textbf{0.996} & \textbf{1.000} & \textbf{0.998} & \textbf{0.004} \\
RF then LLM cascade & 0.993 & \textbf{0.996} & 0.991 & 0.993 & \textbf{0.004} \\
Hybrid LLMs+kNN+RF & 0.990 & 0.983 & 0.998 & 0.991 & 0.018 \\
Dynamic selection & 0.989 & 0.985 & 0.994 & 0.990 & 0.016 \\
Dawid--Skene & 0.988 & 0.983 & 0.994 & 0.989 & 0.018 \\
Gradient boosting stacking & 0.988 & 0.983 & 0.994 & 0.989 & 0.018 \\
MLP stacking & 0.987 & 0.980 & 0.996 & 0.988 & 0.022 \\
Top-7 vote & 0.987 & 0.981 & 0.994 & 0.988 & 0.020 \\
Logistic stacking & 0.987 & 0.981 & 0.994 & 0.988 & 0.020 \\
SVM stacking & 0.987 & 0.981 & 0.994 & 0.988 & 0.020 \\
Naive Bayes stacking & 0.987 & 0.981 & 0.994 & 0.988 & 0.020 \\
Top-5 vote & 0.987 & 0.985 & 0.991 & 0.988 & 0.016 \\
Log-odds vote & 0.987 & 0.985 & 0.991 & 0.988 & 0.016 \\
Decision tree stacking & 0.986 & 0.980 & 0.994 & 0.987 & 0.022 \\
kNN stacking & 0.986 & 0.980 & 0.994 & 0.987 & 0.022 \\
Random forest stacking & 0.986 & 0.981 & 0.992 & 0.987 & 0.020 \\
Top-3 vote & 0.985 & 0.983 & 0.989 & 0.986 & 0.018 \\
Best single LLM & 0.984 & 0.987 & 0.983 & 0.985 & 0.014 \\
Greedy selection & 0.984 & 0.987 & 0.983 & 0.985 & 0.014 \\
AdaBoost & 0.984 & 0.987 & 0.983 & 0.985 & 0.014 \\
Weighted F1 vote$^{\ddagger}$ & 0.925 & 0.985 & 0.868 & 0.923 & 0.014 \\
Any rule$^{\ddagger}$ & 0.633 & 0.584 & 0.996 & 0.736 & 0.752 \\
Majority vote$^{\ddagger}$ & 0.682 & 0.935 & 0.409 & 0.570 & 0.030 \\
Soft (confidence) vote$^{\ddagger}$ & 0.682 & 0.935 & 0.409 & 0.570 & 0.030 \\
All rule$^{\ddagger}$ & 0.485 & 0.000 & 0.000 & 0.000 & 0.000 \\

\end{longtable}}
\noindent\textbf{Ensemble results on 5G-NIDD:} Table~\ref{tab:en} reports all ensemble methods on 5G-NIDD. A $\dagger$ marks a significant gain over the best single LLM and a $\ddagger$ marks a significant loss.

\textbf{Zero-shot.} The best single LLM reaches only 0.513 and finds just 18.5\% of the attacks. All stacking methods and dynamic selection give significant gains. RF stacking is the best LLM-only method with 0.834, which is a relative gain of 63\%. It raises recall to 0.821 with a false positive rate of 0.152. The voting rules fail in this mode. Majority voting falls to 0.447 and finds almost no attacks.

\textbf{Few-shot.} The best single LLM reaches 0.665. Decision tree stacking is the best LLM-only method with 0.817, followed by RF stacking with 0.807 and gradient boosting stacking with 0.803. These gains are significant, and so is the gain of $k$NN stacking at 0.767. Majority voting reaches 0.646, which is close to the best single model. The all rule raises few false alarms but finds only 24\% of the attacks.

\textbf{Retrieval.} All single models are already strong in this mode, and the ensembles stay close to them. Most LLM-only methods lie between 0.985 and 0.990. None of them is significantly better than the best single model at 0.984. Only the all rule is significantly worse, because it misses more attacks. Two models tie on validation and score 0.984 and 0.988 on test. The table uses the first one as the best single model, which slightly favours the ensembles.

\textbf{All 15 runs.} Pooling every classifier does not bring a significant gain. Dynamic selection is the best LLM-only method with 0.989. Weighted voting drops to 0.925 and majority voting to 0.682. The any rule finds almost every attack but flags 75.2\% of the benign flows. The all rule finds no attack.

\textbf{Methods with classical models.} The control without any LLM reaches 0.998 in every block. The hybrid reaches between 0.990 and 0.997, so adding LLM answers to $k$NN and RF does not help. The cascade reaches between 0.989 and 0.994 and also stays below the control.

\textbf{Main insights:} Three points stand out from Table~\ref{tab:en}. First, stacking rescues the weak modes. A model can be wrong in a consistent way, and stacking learns that pattern and corrects it. These gains need labels, so a stacked zero-shot system is no longer label-free. Second, voting fails when most models make the same mistake. Third, retrieval leaves little room for improvement. Boosting and greedy selection often end up copying the strongest model, so they add cost without adding accuracy.

\subsection{Ensemble Results on IDS2025}
{\small
\begin{longtable}{lccccc}
\caption{Ensemble methods on IDS2025. Methods are grouped by mode and ranked by F1. Bold marks the best value in each column within each block. Precision and FPR are compared only among methods whose F1 is at least half of the best F1 in the block.}\label{tab:ei}\\ \head\endfirsthead
\head\endhead \bottomrule\endfoot
\midrule\multicolumn{6}{l}{\textit{Zero-shot}}\\*
kNN+RF control$^{\dagger}$ & \textbf{0.972} & \textbf{0.982} & \textbf{0.963} & \textbf{0.972} & \textbf{0.018} \\
Hybrid LLMs+kNN+RF$^{\dagger}$ & 0.969 & 0.976 & \textbf{0.963} & 0.969 & 0.024 \\
RF then LLM cascade$^{\dagger}$ & 0.942 & 0.971 & 0.912 & 0.940 & 0.028 \\
Random forest stacking$^{\dagger}$ & 0.838 & 0.818 & 0.874 & 0.845 & 0.198 \\
Gradient boosting stacking & 0.832 & 0.810 & 0.870 & 0.839 & 0.208 \\
Decision tree stacking$^{\dagger}$ & 0.826 & 0.848 & 0.798 & 0.822 & 0.146 \\
Any rule & 0.785 & 0.715 & 0.953 & 0.817 & 0.386 \\
Dynamic selection$^{\dagger}$ & 0.819 & 0.831 & 0.804 & 0.817 & 0.166 \\
SVM stacking$^{\dagger}$ & 0.818 & 0.828 & 0.806 & 0.817 & 0.170 \\
Logistic stacking$^{\dagger}$ & 0.817 & 0.825 & 0.807 & 0.816 & 0.174 \\
MLP stacking & 0.816 & 0.826 & 0.804 & 0.815 & 0.172 \\
kNN stacking & 0.805 & 0.801 & 0.815 & 0.808 & 0.206 \\
Best single LLM & 0.795 & 0.827 & 0.750 & 0.787 & 0.160 \\
Greedy selection & 0.795 & 0.827 & 0.750 & 0.787 & 0.160 \\
AdaBoost & 0.795 & 0.827 & 0.750 & 0.787 & 0.160 \\
Naive Bayes stacking$^{\ddagger}$ & 0.717 & 0.758 & 0.644 & 0.696 & 0.210 \\
Top-3 vote$^{\ddagger}$ & 0.727 & 0.825 & 0.583 & 0.684 & 0.126 \\
Log-odds vote$^{\ddagger}$ & 0.718 & 0.822 & 0.562 & 0.667 & 0.124 \\
Dawid--Skene$^{\ddagger}$ & 0.667 & 0.707 & 0.580 & 0.637 & 0.244 \\
Majority vote$^{\ddagger}$ & 0.679 & 0.752 & 0.542 & 0.630 & 0.182 \\
Weighted F1 vote$^{\ddagger}$ & 0.679 & 0.752 & 0.542 & 0.630 & 0.182 \\
Soft (confidence) vote$^{\ddagger}$ & 0.679 & 0.752 & 0.542 & 0.630 & 0.182 \\
All rule$^{\ddagger}$ & 0.545 & 0.805 & 0.130 & 0.223 & 0.032 \\
\pagebreak
\midrule\multicolumn{6}{l}{\textit{Few-shot}}\\*
Hybrid LLMs+kNN+RF$^{\dagger}$ & \textbf{0.973} & 0.978 & 0.969 & \textbf{0.973} & 0.022 \\
kNN+RF control$^{\dagger}$ & 0.972 & \textbf{0.982} & 0.963 & 0.972 & \textbf{0.018} \\
RF then LLM cascade$^{\dagger}$ & 0.948 & 0.934 & 0.967 & 0.950 & 0.070 \\
SVM stacking & 0.863 & 0.812 & 0.949 & 0.875 & 0.224 \\
MLP stacking & 0.858 & 0.811 & 0.937 & 0.870 & 0.222 \\
Gradient boosting stacking & 0.856 & 0.813 & 0.929 & 0.867 & 0.218 \\
Random forest stacking & 0.858 & 0.832 & 0.902 & 0.865 & 0.186 \\
Top-3 vote & 0.839 & 0.774 & 0.963 & 0.858 & 0.286 \\
Decision tree stacking & 0.851 & 0.837 & 0.876 & 0.856 & 0.174 \\
Dynamic selection & 0.842 & 0.800 & 0.917 & 0.855 & 0.234 \\
Best single LLM & 0.839 & 0.799 & 0.912 & 0.851 & 0.234 \\
Greedy selection & 0.839 & 0.799 & 0.912 & 0.851 & 0.234 \\
AdaBoost & 0.839 & 0.799 & 0.912 & 0.851 & 0.234 \\
Log-odds vote & 0.827 & 0.759 & 0.961 & 0.848 & 0.310 \\
Logistic stacking & 0.833 & 0.807 & 0.878 & 0.841 & 0.214 \\
Majority vote & 0.815 & 0.758 & 0.929 & 0.835 & 0.302 \\
Weighted F1 vote & 0.815 & 0.758 & 0.929 & 0.835 & 0.302 \\
Soft (confidence) vote & 0.815 & 0.758 & 0.929 & 0.835 & 0.302 \\
Dawid--Skene & 0.807 & 0.735 & 0.965 & 0.834 & 0.354 \\
Naive Bayes stacking & 0.816 & 0.782 & 0.880 & 0.828 & 0.250 \\
Any rule$^{\ddagger}$ & 0.732 & 0.656 & \textbf{0.988} & 0.788 & 0.528 \\
All rule$^{\ddagger}$ & 0.719 & 0.802 & 0.587 & 0.678 & 0.148 \\
kNN stacking$^{\ddagger}$ & 0.666 & 0.852 & 0.409 & 0.552 & 0.072 \\
\midrule\multicolumn{6}{l}{\textit{Retrieval}}\\*
Hybrid LLMs+kNN+RF & \textbf{0.972} & \textbf{0.982} & 0.963 & \textbf{0.972} & \textbf{0.018} \\
kNN+RF control & \textbf{0.972} & \textbf{0.982} & 0.963 & \textbf{0.972} & \textbf{0.018} \\
RF then LLM cascade & 0.969 & 0.978 & 0.961 & 0.969 & 0.022 \\
Dynamic selection & 0.968 & 0.970 & 0.967 & 0.969 & 0.030 \\
Random forest stacking & 0.967 & 0.972 & 0.963 & 0.967 & 0.028 \\
Majority vote & 0.967 & 0.974 & 0.961 & 0.967 & 0.026 \\
Weighted F1 vote & 0.967 & 0.974 & 0.961 & 0.967 & 0.026 \\
Log-odds vote & 0.967 & 0.974 & 0.961 & 0.967 & 0.026 \\
Soft (confidence) vote & 0.967 & 0.974 & 0.961 & 0.967 & 0.026 \\
Dawid--Skene & 0.967 & 0.974 & 0.961 & 0.967 & 0.026 \\
Naive Bayes stacking & 0.967 & 0.974 & 0.961 & 0.967 & 0.026 \\
Best single LLM & 0.966 & 0.970 & 0.963 & 0.966 & 0.030 \\
Greedy selection & 0.966 & 0.970 & 0.963 & 0.966 & 0.030 \\
AdaBoost & 0.966 & 0.970 & 0.963 & 0.966 & 0.030 \\
Logistic stacking & 0.966 & 0.970 & 0.963 & 0.966 & 0.030 \\
Top-3 vote & 0.965 & 0.970 & 0.961 & 0.965 & 0.030 \\
kNN stacking & 0.965 & 0.974 & 0.957 & 0.965 & 0.026 \\
SVM stacking & 0.964 & 0.965 & 0.965 & 0.965 & 0.036 \\
Gradient boosting stacking & 0.964 & 0.968 & 0.961 & 0.964 & 0.032 \\
MLP stacking & 0.964 & 0.968 & 0.961 & 0.964 & 0.032 \\
Decision tree stacking & 0.958 & 0.968 & 0.949 & 0.958 & 0.032 \\
All rule & 0.958 & 0.978 & 0.939 & 0.958 & 0.022 \\
Any rule$^{\ddagger}$ & 0.940 & 0.912 & \textbf{0.974} & 0.942 & 0.096 \\
\midrule\multicolumn{6}{l}{\textit{All 15 runs}}\\*
kNN+RF control & \textbf{0.972} & \textbf{0.982} & 0.963 & \textbf{0.972} & \textbf{0.018} \\
Hybrid LLMs+kNN+RF & 0.969 & 0.976 & 0.963 & 0.969 & 0.024 \\
Top-7 vote & 0.967 & 0.969 & 0.967 & 0.968 & 0.032 \\
Top-5 vote & 0.967 & 0.974 & 0.961 & 0.967 & 0.026 \\
Logistic stacking & 0.966 & 0.968 & 0.965 & 0.967 & 0.032 \\
Best single LLM & 0.966 & 0.970 & 0.963 & 0.966 & 0.030 \\
Log-odds vote & 0.966 & 0.970 & 0.963 & 0.966 & 0.030 \\
Dawid--Skene & 0.966 & 0.972 & 0.961 & 0.966 & 0.028 \\
Random forest stacking & 0.966 & 0.972 & 0.961 & 0.966 & 0.028 \\
SVM stacking & 0.966 & 0.972 & 0.961 & 0.966 & 0.028 \\
Naive Bayes stacking & 0.966 & 0.972 & 0.961 & 0.966 & 0.028 \\
Greedy selection & 0.966 & 0.974 & 0.959 & 0.966 & 0.026 \\
Top-3 vote & 0.965 & 0.970 & 0.961 & 0.965 & 0.030 \\
kNN stacking & 0.964 & 0.959 & 0.971 & 0.965 & 0.042 \\
Dynamic selection & 0.962 & 0.964 & 0.961 & 0.963 & 0.036 \\
Gradient boosting stacking & 0.961 & 0.974 & 0.949 & 0.961 & 0.026 \\
RF then LLM cascade & 0.959 & 0.961 & 0.959 & 0.960 & 0.040 \\
MLP stacking & 0.953 & 0.955 & 0.953 & 0.954 & 0.046 \\
AdaBoost$^{\ddagger}$ & 0.951 & 0.949 & 0.955 & 0.952 & 0.052 \\
Decision tree stacking$^{\ddagger}$ & 0.935 & 0.947 & 0.921 & 0.934 & 0.052 \\
Weighted F1 vote$^{\ddagger}$ & 0.930 & 0.907 & 0.959 & 0.932 & 0.100 \\
Soft (confidence) vote$^{\ddagger}$ & 0.903 & 0.869 & 0.951 & 0.908 & 0.146 \\
Majority vote$^{\ddagger}$ & 0.902 & 0.869 & 0.949 & 0.907 & 0.146 \\
Any rule$^{\ddagger}$ & 0.715 & 0.639 & \textbf{1.000} & 0.779 & 0.576 \\
All rule$^{\ddagger}$ & 0.557 & 0.984 & 0.124 & 0.220 & 0.002 \\

\end{longtable}}
\noindent\textbf{Ensemble results on IDS2025:} Table~\ref{tab:ei} reports all ensemble methods on IDS2025. A $\dagger$ marks a significant gain over the best single LLM and a $\ddagger$ marks a significant loss. We discuss the four blocks of the table in turn.

\textbf{Zero-shot.} The best single LLM reaches 0.795. RF stacking is the best LLM-only method with 0.838, which is a relative gain of 5\%. Decision tree, SVM and logistic stacking and dynamic selection also give significant gains. The voting rules do the opposite. Majority voting falls to 0.679 and Dawid--Skene to 0.667, both significant losses. The weaker models find few attacks and outvote the best one, so recall drops from 0.750 to 0.542 under majority voting. The any rule raises recall to 0.953, but its false positive rate is 0.386. The all rule finds only 13\% of the attacks.

\textbf{Few-shot.} The best single LLM reaches 0.839. SVM stacking is the highest LLM-only method with 0.863, followed by MLP and RF stacking with 0.858. None of these gains is significant after adjustment. Majority voting reaches 0.815 with a recall of 0.929, but its false positive rate rises to 0.302. The choice of meta-learner also matters. $k$NN stacking falls to 0.666, which is a significant loss.

\textbf{Retrieval.} All single models are already strong in this mode, and the ensembles stay close to them. Most LLM-only methods lie between 0.964 and 0.968. None of them is significantly better than the best single model at 0.966. Only the any rule is significantly worse, because it raises more false alarms.

\textbf{All 15 runs.} Pooling every classifier does not help. Top-5 and top-7 voting reach 0.967 because they keep only strong members. Majority voting drops to 0.902 and soft voting to 0.903. AdaBoost drops to 0.951 and decision tree stacking to 0.935. All of these four losses are significant. The any rule finds every attack but flags 57.6\% of the benign flows.

\textbf{Methods with classical models.} The control without any LLM reaches 0.972 in every block. The hybrid reaches between 0.969 and 0.973, so adding LLM answers to $k$NN and RF changes very little. The cascade reaches between 0.942 and 0.969 and stays below the control in every block.

\textbf{Main insights:} Three points stand out from Table~\ref{tab:ei}. First, the gains from combining LLMs are much smaller than on 5G-NIDD and are significant only in zero-shot mode. The interpretation is that stronger base models leave fewer errors to correct. Second, simple voting can harm the result when weak members outnumber strong ones. Third, selecting strong members or learning their weights protects the ensemble, but a poorly suited meta-learner can still do much worse than a single model.

\begin{figure}[H]\centering\includegraphics[width=\textwidth]{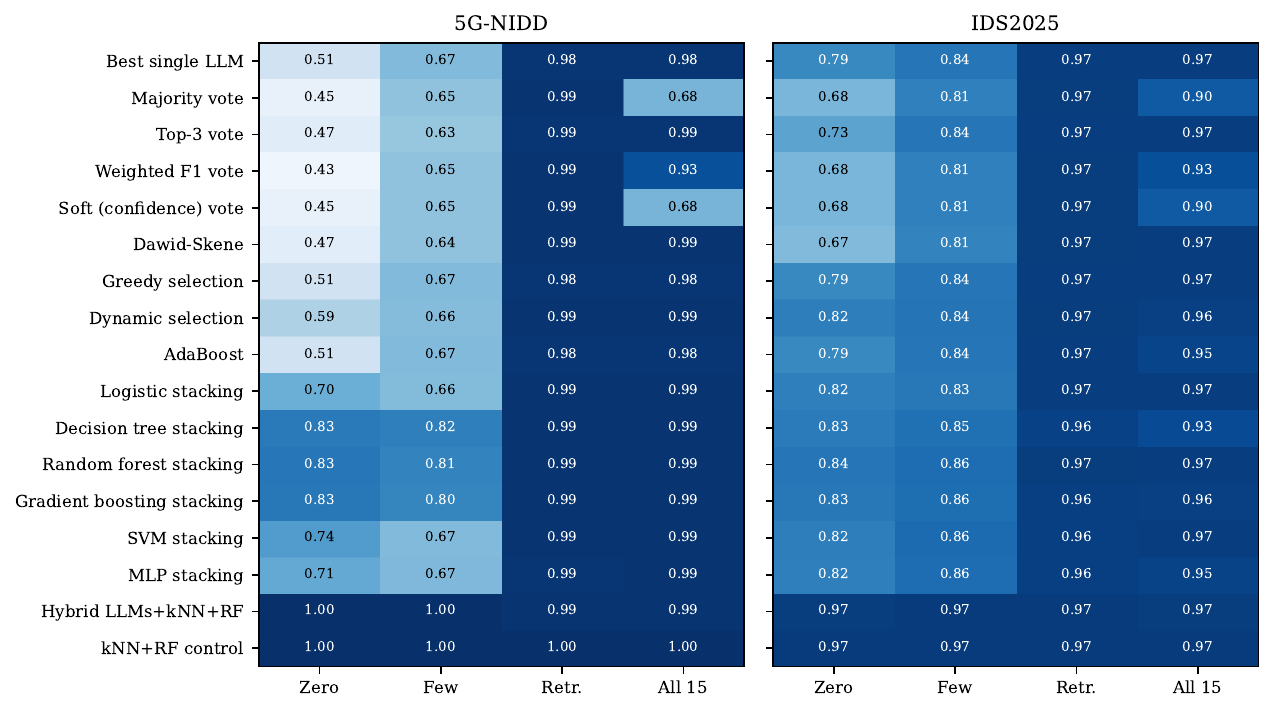}
\caption{Test accuracy of selected methods in each mode. Both panels use the same rows.}\label{fig:acc}\end{figure}

\bigskip
\noindent\textbf{Comparison of methods across modes:} Figure~\ref{fig:acc} shows that the retrieval column is dark for every method on both datasets, so the choice of combiner matters little when the base models are strong. The zero-shot and few-shot columns vary much more, mainly on 5G-NIDD, where the tree based stacking methods stand well above the voting rules. The two bottom rows remain dark in every column because they use $k$NN and RF. The figure also shows how strongly voting depends on the mode. On 5G-NIDD, majority voting rises from 0.447 in zero-shot mode to 0.646 in few-shot mode and to 0.987 in retrieval mode. On IDS2025, it rises from 0.679 to 0.815 and then to 0.967. RF stacking depends much less on the mode and stays above 0.80 in every column on both datasets. The column for all 15 runs shows that more members do not guarantee a better result. For example, a majority vote over all runs reaches only 0.682 on 5G-NIDD, which is far below the same vote in retrieval mode. In practice, a user should first choose a strong prompting mode and then choose the combiner. When retrieval is not possible and labelled validation flows are available, stacking is the safer choice among the LLM-only methods.

\subsection{Which Diversity Helps}\label{sec:diversity}
An ensemble needs members that disagree in useful ways. We test three sources of diversity. They are different models, different prompting modes and different few-shot examples.

The few-shot examples in this section differ from those used elsewhere in the paper. All other results use one fixed set of examples, which we call the main draw. Here we add two more random draws. Each draw has the same composition of four benign flows and one flow of every attack type, but the flows themselves are different. The test flows stay the same, so any change in accuracy comes from the examples. Table~\ref{tab:bag} compares the three draws and their majority vote. Table~\ref{tab:bs} shows what happens when stacking reads all three.

\begin{table}[H]\centering\small
\caption{Few-shot bagging on 5G-NIDD. Test accuracy is shown for three example draws and for their majority vote. Bold marks the best accuracy in each row.}\label{tab:bag}
\begin{tabular}{lcccc}\toprule Model & Draw 1 (main) & Draw 2 & Draw 3 & Bagged vote\\\midrule
Qwen2.5 (72B)&0.665&\textbf{0.687}&0.642&0.623\\ Gemma4 (26B)&0.581&0.530&0.570&\textbf{0.640}\\ Llama3.3 (70B)&0.624&0.677&\textbf{0.692}&0.644\\ Qwen3.8 (27B)&\textbf{0.583}&0.526&0.542&0.565\\ Phi4&\textbf{0.651}&0.622&0.571&0.629\\\bottomrule\end{tabular}\end{table}
\begin{table}[H]\centering\small
\caption{Stacking on one draw compared with stacking on three bagged draws (5G-NIDD, few-shot). RF is averaged over 10 seeds. The McNemar $p$-values are unadjusted and use seed 0 for RF. Bold marks the best accuracy in each row.}\label{tab:bs}
\begin{tabular}{lccc}\toprule Meta-learner & One draw & Three draws bagged & $p$\\\midrule
Random forest&0.811&\textbf{0.868}&$<$0.001\\ Gradient boosting&0.803&\textbf{0.859}&$<$0.001\\ Logistic regression&0.664&\textbf{0.732}&$<$0.001\\\bottomrule\end{tabular}\end{table}
\newpage
\textbf{Voting over example draws is not reliable.} Table~\ref{tab:bag} shows three random draws of the few-shot examples. The bagged vote helps some models and hurts others. A majority over all 15 few-shot runs reaches 0.615. On IDS2025 the bagged votes reach 0.806 for Qwen2.5, 0.801 for Llama3.3 and 0.737 for Gemma4. These IDS2025 draws were run on test flows only.

Table~\ref{tab:bag} also shows how sensitive few-shot prompting is to the chosen examples. For instance, Llama3.3 ranges from 0.624 to 0.692 across the three draws. The bagged vote beats the main draw for Gemma4 and Llama3.3 only. It is below the main draw for the other three models. Reporting a single draw can therefore overstate or understate a model.

\textbf{Stacking over example draws does help.} Table~\ref{tab:bs} shows that all three meta-learners improve with bagged inputs. For example, RF rises from 0.811 to 0.868. The interpretation is that several draws give a more stable view of each model. We chose this analysis after seeing other results. It should be confirmed on new data.

The gains in Table~\ref{tab:bs} are between 0.056 and 0.068 in accuracy. They are similar for tree-based and linear meta-learners. This suggests that the benefit comes from the extra inputs and not from one particular combiner. The price is three times as many LLM calls.

\textbf{Mixing modes by voting is harmful.} We vote over the three modes of one model. For all five models and both datasets, the vote is worse than the best mode alone. The weak modes pull down the strong one.

\textbf{Main insights:} Three points stand out about diversity. First, the choice of few-shot examples has a large effect on accuracy, and a majority vote over different draws does not reliably remove it. Second, stacking makes better use of the same draws. It raises the accuracy of all three meta-learners, although it needs three times as many LLM calls. We chose this analysis after seeing other results, so it should be confirmed on new data. Third, more diversity is not always better. Voting across prompting modes is worse than using the best mode alone, because the weak modes outweigh the strong one. In short, diversity helps when a combiner can learn which member to trust.

\subsection{Runtime Analysis}
\begin{table}[H]\centering\small
\caption{Median LLM response time per flow in seconds on the test split. Z is zero-shot, F is few-shot and R is retrieval. The times come from a shared and rate-limited service, so they are only indicative. Bold marks the fastest model in each column.}\label{tab:time}
\begin{tabular}{lcccccc}\toprule & \multicolumn{3}{c}{5G-NIDD} & \multicolumn{3}{c}{IDS2025}\\ Model & Z & F & R & Z & F & R\\\midrule Qwen2.5 (72B) & 0.95 & 0.99 & 2.87 & 1.90 & 1.53 & 5.40 \\
Gemma4 (26B) & \textbf{0.27} & \textbf{0.27} & \textbf{0.27} & \textbf{0.40} & \textbf{0.50} & \textbf{0.40} \\
Llama3.3 (70B) & 0.93 & 1.02 & 2.74 & 1.23 & 1.69 & 5.04 \\
Qwen3.8 (27B) & 13.11 & 7.83 & 16.03 & 27.29 & 13.22 & 13.45 \\
Phi4 & 4.01 & 12.89 & 15.53 & 3.15 & 2.45 & 2.67 \\
\midrule All five, sequential & 19.27 & 23.01 & 37.44 & 33.97 & 19.39 & 26.96 \\
\bottomrule\end{tabular}\end{table}
\begin{table}[H]\centering\small
\caption{Cost of the combiner itself on 5G-NIDD with five few-shot inputs and one CPU run. Bold marks the lowest time in each column.}\label{tab:fit}
\begin{tabular}{lcc}\toprule Meta-learner & Fit time (s) & Prediction time per flow (ms)\\\midrule Logistic regression & 0.029 & \textbf{0.000} \\
Decision tree & \textbf{0.001} & \textbf{0.000} \\
Random forest & 0.251 & 0.023 \\
Gradient boosting & 0.046 & 0.001 \\
SVM & 0.003 & 0.006 \\
kNN & \textbf{0.001} & 0.003 \\
Naive Bayes & 0.002 & \textbf{0.000} \\
MLP & 0.103 & \textbf{0.000} \\
\bottomrule\end{tabular}\end{table}
\textbf{LLM calls dominate the cost.} Table~\ref{tab:time} shows the response time of each model. A five-model ensemble needs five calls for every flow. Using all modes needs 15 calls. Table~\ref{tab:fit} shows that the combiner itself adds less than 1 ms per flow.

Table~\ref{tab:time} shows large differences between models. Gemma4 needs 0.27 to 0.50 s per flow. Qwen3.8 needs between about 8 and 27 s. Calling all five models in turn takes 19 to 37 s per flow. Parallel calls would reduce this to the time of the slowest member. Retrieval mode is slower for Qwen2.5 and Llama3.3 on both datasets. Table~\ref{tab:fit} shows that RF is the slowest combiner to fit at 0.251 s. All combiners predict in far less than 1 ms. The insight is that the members of an ensemble decide its cost and the combiner does not.

\textbf{Main insights:} Three points stand out from the runtime analysis. First, the cost of an ensemble comes almost entirely from the LLM calls, while the combiner adds very little. The choice of members therefore matters much more for speed than the choice of combiner. Second, one fast model is often enough. In retrieval mode, Gemma4 answers in under 0.5 s and its accuracy is within 0.002 of the best LLM-only ensemble on both datasets. Third, calling an LLM for every flow is slow, even with the fastest model. A cascade can reduce this load, since RF is confident enough to decide about 97\% of the test flows on 5G-NIDD and 87\% on IDS2025. Only the remaining flows would be sent to the LLMs.

\subsection{Classification Visualization}
\begin{figure}[H]\centering\includegraphics[width=0.92\textwidth]{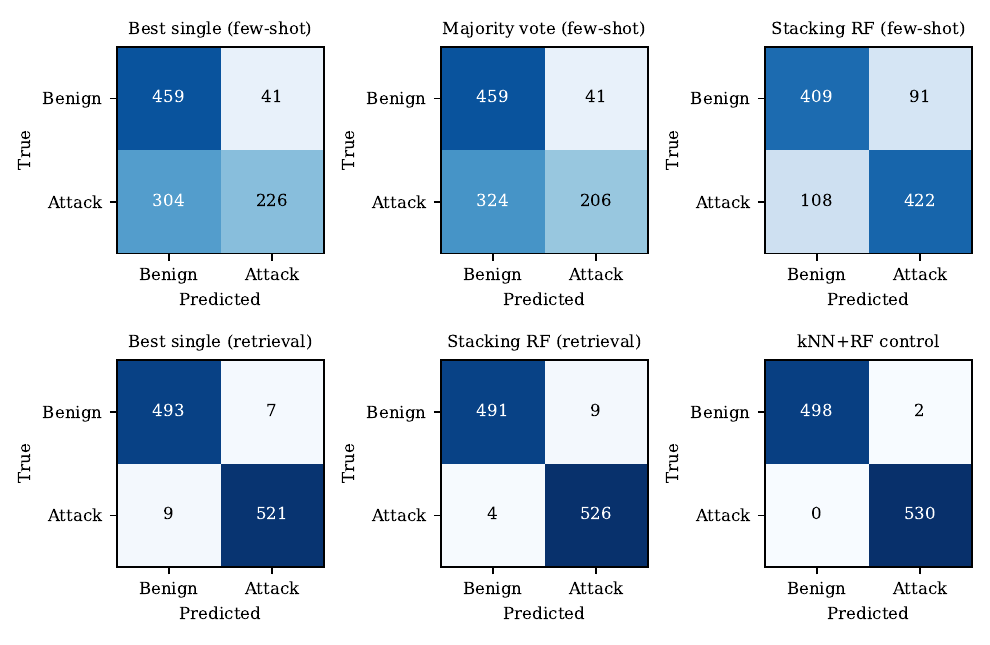}
\caption{Confusion matrices for selected methods on 5G-NIDD.}\label{fig:cmn}\end{figure}

\begin{figure}[H]\centering\includegraphics[width=0.8\textwidth]{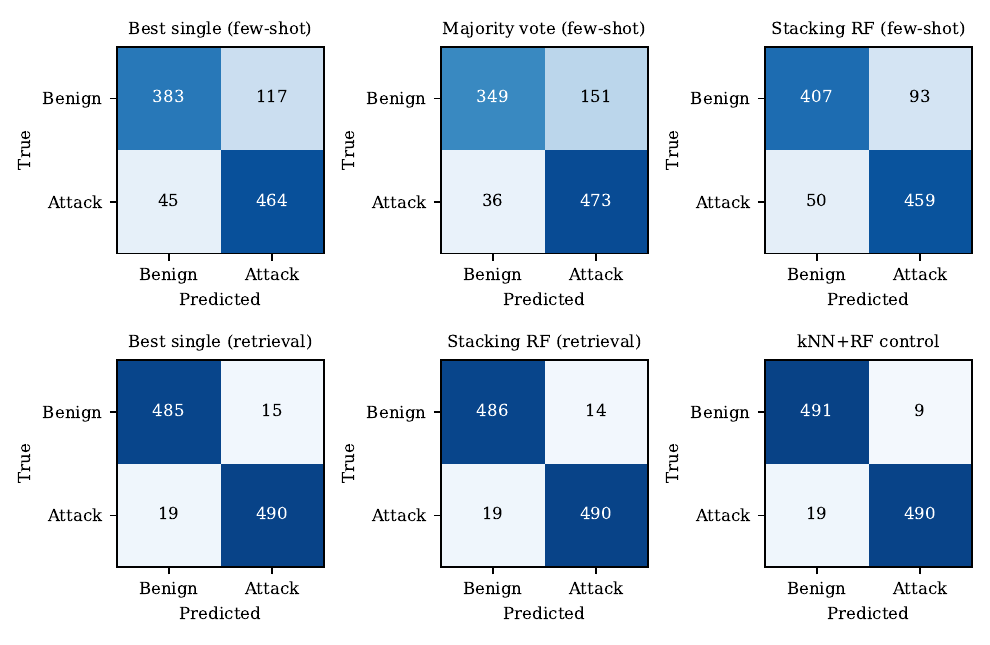}
\caption{Confusion matrices for selected methods on IDS2025.}\label{fig:cmi}\end{figure}

Figures~\ref{fig:cmn} and~\ref{fig:cmi} show where the errors occur. Each matrix counts correct and wrong decisions for both classes. They separate missed attacks from false alarms, which have different costs for an analyst.

\indent\textbf{Errors on 5G-NIDD:} Figure~\ref{fig:cmn} shows that the main few-shot error on 5G-NIDD is missed attacks. The best single LLM misses 304 of 530 attacks and raises 41 false alarms. Majority voting misses even more at 324. RF stacking cuts the misses to 108 but raises the false alarms to 91. In retrieval mode, the best single LLM makes 7 false alarms and 9 misses. RF stacking changes these to 9 and 4. The control makes 2 false alarms and misses nothing.

\indent\textbf{Errors on IDS2025:} Figure~\ref{fig:cmi} shows the opposite bias on IDS2025. In few-shot mode, the best single LLM raises 117 false alarms and misses 45 attacks. Majority voting raises 151 false alarms. RF stacking lowers them to 93. In retrieval mode, the single model and the stack are almost identical. The control raises fewer false alarms but misses the same number of 19 attacks. The insight is that the direction of LLM errors depends on the dataset. A combiner must therefore be fitted again for each network.

\subsection{Detection of Unseen Attacks}\label{sec:unseen}
New attack types appear over time. A detector learns or is shown the attacks that are known today, but an attacker may use a different one tomorrow. A model that only recognizes familiar patterns can then miss it. We test this case by hiding one attack type at a time. The hidden type is removed from the few-shot examples, the retrieval pool and all training data. The test set then holds flows of the hidden type and 150 benign flows. We measure the recall on the hidden type and the false positive rate on the benign flows. For 5G-NIDD, we hide the TCP connect scan, HTTP flood, slow-rate DoS and UDP flood. For IDS2025, we hide the DoS and DDoS, port scan, brute force and botnet families.

The ``RF OR'' rules flag a flow if either RF or the LLMs flag it. The system prompt lists common attack categories as examples. The hidden types are therefore absent from the labelled data but are not absent from the instructions.

\begin{table}[!b]\centering\small
\caption{Unseen attacks on 5G-NIDD. Each hidden type has 100 flows. The last two columns give the mean recall and the mean FPR. Bold marks the best value in each column. FPR is compared only among methods whose mean recall is at least half of the best mean recall.}\label{tab:un}
\resizebox{\textwidth}{!}{\begin{tabular}{lcccccc}\toprule Method & TCP connect scan & HTTP flood & Slow-rate DoS & UDP flood & Mean recall & Mean FPR\\\midrule RF alone & 0.45 & 0.75 & \textbf{1.00} & 0.00 & 0.55 & \textbf{0.00} \\
kNN alone & 0.49 & 0.68 & 0.43 & 0.00 & 0.40 & 0.02 \\
Retrieval majority & 0.49 & 0.35 & 0.19 & 0.00 & 0.26 & 0.01 \\
Few-shot majority & \textbf{1.00} & 0.32 & 0.12 & 0.00 & 0.36 & 0.07 \\
Zero-shot any rule & 0.63 & 0.32 & 0.10 & \textbf{0.84} & 0.47 & 0.50 \\
All 15, at least 2 & \textbf{1.00} & 0.47 & 0.26 & 0.34 & 0.52 & 0.31 \\
Few-shot RF stacking & \textbf{1.00} & 0.57 & 0.71 & 0.53 & 0.70 & 0.23 \\
RF OR retrieval majority & 0.49 & 0.79 & \textbf{1.00} & 0.00 & 0.57 & 0.01 \\
RF OR few-shot majority & \textbf{1.00} & 0.77 & \textbf{1.00} & 0.00 & 0.69 & 0.07 \\
RF OR zero-shot (2+) & 0.92 & 0.75 & \textbf{1.00} & 0.33 & 0.75 & 0.20 \\
RF OR all 15 (2+) & \textbf{1.00} & \textbf{0.82} & \textbf{1.00} & 0.34 & \textbf{0.79} & 0.31 \\
Novelty routing q99 (retrieval) & 0.45 & 0.78 & \textbf{1.00} & 0.00 & 0.56 & \textbf{0.00} \\
\bottomrule\end{tabular}}\end{table}
\begin{figure}[H]\centering\includegraphics[width=0.75\textwidth]{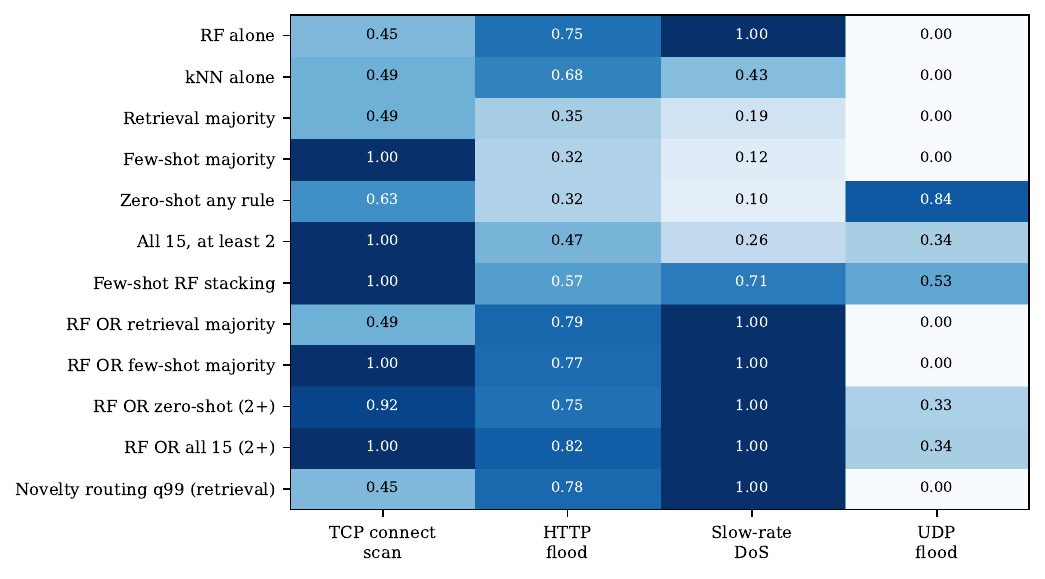}
\caption{Recall on hidden attack types in 5G-NIDD.}\label{fig:un}\end{figure}
\begin{table}[H]\centering\small
\caption{Unseen attacks on IDS2025 with two LLMs. The hidden families have 100, 100, 78 and 14 flows. Bold marks the best value in each column. FPR is compared only among methods whose mean recall is at least half of the best mean recall.}\label{tab:ui}
\resizebox{\textwidth}{!}{\begin{tabular}{lcccccc}\toprule Method & DoS/DDoS & Port scan & Brute force & Botnet & Mean recall & Mean FPR\\\midrule RF alone & 0.00 & 0.00 & 0.08 & 0.00 & 0.02 & 0.02 \\
Gemma4 zero-shot & 0.26 & 0.30 & 0.35 & 0.07 & 0.24 & 0.05 \\
Gemma4 few-shot & 0.34 & \textbf{1.00} & \textbf{1.00} & 0.50 & 0.71 & 0.21 \\
Gemma4 retrieval & 0.06 & 0.00 & 0.37 & 0.00 & 0.11 & 0.02 \\
Qwen2.5 zero-shot & 0.79 & 0.90 & 0.32 & 0.29 & 0.57 & 0.20 \\
Qwen2.5 few-shot & 0.73 & \textbf{1.00} & 0.13 & \textbf{0.64} & 0.63 & 0.23 \\
Qwen2.5 retrieval & 0.04 & 0.04 & 0.35 & 0.00 & 0.11 & 0.01 \\
Few-shot either flags & \textbf{0.91} & \textbf{1.00} & \textbf{1.00} & \textbf{0.64} & \textbf{0.89} & 0.31 \\
Few-shot both flag & 0.16 & \textbf{1.00} & 0.13 & 0.50 & 0.45 & \textbf{0.12} \\
RF OR few-shot either & \textbf{0.91} & \textbf{1.00} & \textbf{1.00} & \textbf{0.64} & \textbf{0.89} & 0.32 \\
RF OR few-shot both & 0.16 & \textbf{1.00} & 0.21 & 0.50 & 0.47 & 0.14 \\
\bottomrule\end{tabular}}\end{table}
\textbf{LLMs complement the random forest on unseen attacks.} Table~\ref{tab:un} and Figure~\ref{fig:un} show the results on 5G-NIDD. Adding the few-shot LLM majority to RF raises mean recall from 0.55 to 0.69. The FPR is 0.07. Most of the gain comes from the TCP connect scan, where recall rises from 0.45 to 1.00. The interpretation is that LLMs bring outside knowledge of attacks that RF never saw.

Table~\ref{tab:un} shows that no single detector covers all four hidden types. RF finds all slow-rate DoS flows but no UDP flood. The few-shot majority finds every TCP connect scan but only 0.12 of the slow-rate DoS flows. The UDP flood is the hardest type. RF and the retrieval rules find none of it. The zero-shot any rule finds 0.84 of it but has a mean FPR of 0.50. Few-shot RF stacking finds 0.53 with a mean FPR of 0.23. The rule that adds all 15 classifiers to RF reaches the highest mean recall of 0.79 with an FPR of 0.31. Figure~\ref{fig:un} shows this as a pattern of dark and light cells. The dark cells of RF and of the LLM rules fall in different columns. This complementarity is why the combined rules gain recall.

\textbf{The effect is larger on IDS2025.} Table~\ref{tab:ui} shows that RF alone detects almost none of the hidden families. Its mean recall is 0.02. Flagging when either of two few-shot LLMs does so reaches 0.89. The price is a high FPR of 0.31.

Table~\ref{tab:ui} also shows that the two LLMs differ by attack family. Both few-shot models find every port scan. Gemma4 finds every brute force flow while Qwen2.5 finds only 0.13. Qwen2.5 is much better on DoS and DDoS. Either model alone reaches a mean recall of at most 0.71. Their union reaches 0.89. Retrieval mode reaches only 0.11 because the neighbours come from other attack types or from benign traffic. The insight is that diversity between LLMs is most useful for attacks that are missing from the labelled data.

\textbf{Retrieval cannot find what the pool does not contain.} No retrieval ensemble detects the hidden UDP flood. The retrieved neighbours never show an example of this attack.

\subsection{Comparison with Classical Models}\label{sec:classical}
Stacking uses labelled flows. A fair question is what a classical model can do with the same labels. We therefore train an RF on the validation flows only.

\textbf{RF beats stacking in zero-shot and few-shot modes.} On 5G-NIDD, this RF reaches 0.984. It is significantly better than RF or gradient boosting stacking of the LLMs ($p<0.001$). On IDS2025 it reaches 0.941 with an FPR of 0.062. RF stacking of the LLMs reaches only 0.838 in zero-shot and 0.858 in few-shot. Both are significantly worse than this RF ($p<0.001$). These $p$-values are unadjusted.

\textbf{The stronger LLM stacks use more labels.} On 5G-NIDD, retrieval stacking is not significantly different from this RF. On IDS2025 it reaches 0.967 and is significantly above this RF ($p<0.001$). The best single LLM in retrieval mode reaches 0.966 and is also above it ($p=0.001$). However, retrieval also uses the large labelled pool. An RF trained on that pool reaches 0.969. It is not significantly different from the best single LLM ($p=0.71$) or from retrieval stacking ($p=0.85$).

\textbf{LLMs do not improve classical models on known attacks.} The hybrid is never significantly better than the control. On 5G-NIDD it is significantly worse in retrieval mode and with all 15 classifiers ($p=0.008$, unadjusted). We conclude that LLM ensembles should not replace classical models for known attacks.

\subsection{Statistical Significance}
\begin{figure}[H]\centering\includegraphics[width=\textwidth]{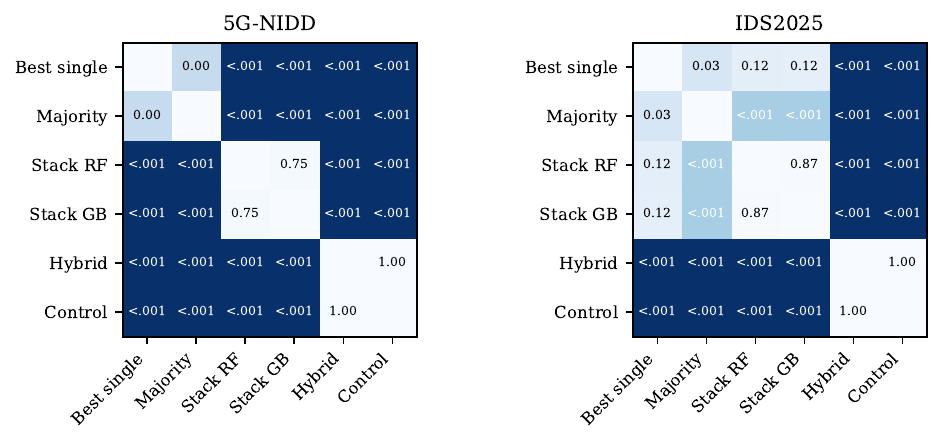}
\caption{Pairwise McNemar $p$-values in few-shot mode. Darker cells show smaller $p$-values.}\label{fig:pv}\end{figure}

Tables~\ref{tab:pf} and~\ref{tab:pr} compare six methods pair by pair. $W_1$ is the number of flows that only Method~1 gets right. $W_2$ is the same count for Method~2. The significantly better method is shown in bold. Both are bold if there is no significant difference. These $p$-values are unadjusted. Figure~\ref{fig:pv} shows the few-shot values.

\indent\textbf{Significance in few-shot mode:} Table~\ref{tab:pf} shows large and clear differences in few-shot mode. On 5G-NIDD, RF stacking is right on 196 flows that the best single LLM gets wrong. The reverse happens on 50 flows. The control is right on 343 flows that the best single LLM misses and never loses a flow to it. On IDS2025, the gain of RF stacking over the best single LLM is 75 against 56 flows and is not significant. The hybrid and the control differ on very few flows on both datasets.

\indent\textbf{Significance in retrieval mode:} Table~\ref{tab:pr} shows a different picture in retrieval mode. Most pairs differ on only a handful of flows. For example, majority voting and RF stacking disagree on two flows of 5G-NIDD. On IDS2025 no pair is significantly different. On 5G-NIDD the significant pairs all involve the control. With so few disagreements, the test cannot separate small gains.

Figure~\ref{fig:pv} summarizes the few-shot tests as a matrix. Most cells are dark, which indicates small $p$-values. The light cells link methods with similar behavior, such as the two stacking methods or the hybrid and the control. The insight is that adding classical inputs changes decisions far more than changing the meta-learner.
\begin{table}[H]\centering\scriptsize\caption{Pairwise tests in few-shot mode. 5G-NIDD is on the left and IDS2025 is on the right.}\label{tab:pf}
\begin{tabular}{llcc@{\hspace{1.5em}}llcc}\toprule \multicolumn{4}{c}{\textbf{5G-NIDD}} & \multicolumn{4}{c}{\textbf{IDS2025}}\\\cmidrule(r){1-4}\cmidrule(l){5-8} Method 1 & Method 2 & $W_1/W_2$ & $p$ & Method 1 & Method 2 & $W_1/W_2$ & $p$\\\midrule
\textbf{Best single} & Majority & 32/12 & 0.004 & \textbf{Best single} & Majority & 72/47 & 0.027 \\
Best single & \textbf{Stack RF} & 50/196 & $<$0.001 & \textbf{Best single} & \textbf{Stack RF} & 56/75 & 0.115 \\
Best single & \textbf{Stack GB} & 52/194 & $<$0.001 & \textbf{Best single} & \textbf{Stack GB} & 45/62 & 0.122 \\
Best single & \textbf{Hybrid} & 0/342 & $<$0.001 & Best single & \textbf{Hybrid} & 17/152 & $<$0.001 \\
Best single & \textbf{Control} & 0/343 & $<$0.001 & Best single & \textbf{Control} & 21/155 & $<$0.001 \\
Majority & \textbf{Stack RF} & 61/227 & $<$0.001 & Majority & \textbf{Stack RF} & 52/96 & $<$0.001 \\
Majority & \textbf{Stack GB} & 63/225 & $<$0.001 & Majority & \textbf{Stack GB} & 46/88 & $<$0.001 \\
Majority & \textbf{Hybrid} & 0/362 & $<$0.001 & Majority & \textbf{Hybrid} & 20/180 & $<$0.001 \\
Majority & \textbf{Control} & 0/363 & $<$0.001 & Majority & \textbf{Control} & 20/179 & $<$0.001 \\
\textbf{Stack RF} & \textbf{Stack GB} & 46/42 & 0.749 & \textbf{Stack RF} & \textbf{Stack GB} & 20/18 & 0.871 \\
Stack RF & \textbf{Hybrid} & 0/196 & $<$0.001 & Stack RF & \textbf{Hybrid} & 13/129 & $<$0.001 \\
Stack RF & \textbf{Control} & 0/197 & $<$0.001 & Stack RF & \textbf{Control} & 14/129 & $<$0.001 \\
Stack GB & \textbf{Hybrid} & 1/201 & $<$0.001 & Stack GB & \textbf{Hybrid} & 19/137 & $<$0.001 \\
Stack GB & \textbf{Control} & 0/201 & $<$0.001 & Stack GB & \textbf{Control} & 19/136 & $<$0.001 \\
\textbf{Hybrid} & \textbf{Control} & 0/1 & 1.000 & \textbf{Hybrid} & \textbf{Control} & 4/3 & 1.000 \\
\bottomrule\end{tabular}\end{table}
\begin{table}[H]\centering\scriptsize\caption{Pairwise tests in retrieval mode. 5G-NIDD is on the left and IDS2025 is on the right.}\label{tab:pr}
\begin{tabular}{llcc@{\hspace{1.5em}}llcc}\toprule \multicolumn{4}{c}{\textbf{5G-NIDD}} & \multicolumn{4}{c}{\textbf{IDS2025}}\\\cmidrule(r){1-4}\cmidrule(l){5-8} Method 1 & Method 2 & $W_1/W_2$ & $p$ & Method 1 & Method 2 & $W_1/W_2$ & $p$\\\midrule
\textbf{Best single} & \textbf{Majority} & 1/4 & 0.375 & \textbf{Best single} & \textbf{Majority} & 5/6 & 1.000 \\
\textbf{Best single} & \textbf{Stack RF} & 2/5 & 0.453 & \textbf{Best single} & \textbf{Stack RF} & 4/5 & 1.000 \\
\textbf{Best single} & \textbf{Stack GB} & 3/8 & 0.227 & \textbf{Best single} & \textbf{Stack GB} & 5/3 & 0.727 \\
\textbf{Best single} & \textbf{Hybrid} & 2/8 & 0.109 & \textbf{Best single} & \textbf{Hybrid} & 10/16 & 0.327 \\
Best single & \textbf{Control} & 1/15 & $<$0.001 & \textbf{Best single} & \textbf{Control} & 12/18 & 0.362 \\
\textbf{Majority} & \textbf{Stack RF} & 1/1 & 1.000 & \textbf{Majority} & \textbf{Stack RF} & 2/2 & 1.000 \\
\textbf{Majority} & \textbf{Stack GB} & 2/4 & 0.688 & \textbf{Majority} & \textbf{Stack GB} & 9/6 & 0.607 \\
\textbf{Majority} & \textbf{Hybrid} & 1/4 & 0.375 & \textbf{Majority} & \textbf{Hybrid} & 9/14 & 0.405 \\
Majority & \textbf{Control} & 1/12 & 0.003 & \textbf{Majority} & \textbf{Control} & 10/15 & 0.424 \\
\textbf{Stack RF} & \textbf{Stack GB} & 1/3 & 0.625 & \textbf{Stack RF} & \textbf{Stack GB} & 8/5 & 0.581 \\
\textbf{Stack RF} & \textbf{Hybrid} & 1/4 & 0.375 & \textbf{Stack RF} & \textbf{Hybrid} & 9/14 & 0.405 \\
Stack RF & \textbf{Control} & 1/12 & 0.003 & \textbf{Stack RF} & \textbf{Control} & 11/16 & 0.442 \\
\textbf{Stack GB} & \textbf{Hybrid} & 2/3 & 1.000 & \textbf{Stack GB} & \textbf{Hybrid} & 10/18 & 0.185 \\
Stack GB & \textbf{Control} & 1/10 & 0.012 & \textbf{Stack GB} & \textbf{Control} & 12/20 & 0.215 \\
Hybrid & \textbf{Control} & 0/8 & 0.008 & \textbf{Hybrid} & \textbf{Control} & 3/3 & 1.000 \\
\bottomrule\end{tabular}\end{table}

\subsection{Discussion}
This section brings together the findings of the study and explains what they mean in practice.

\textbf{What holds on both datasets.} Retrieval is the strongest prompting mode on both 5G-NIDD and IDS2025. In that mode, no LLM-only ensemble is significantly better than the best single model. The quality of the examples in the prompt therefore matters more than the way in which the answers are combined.

\textbf{When ensembling helps.} Stacking helps most when the base models are weak. In zero-shot mode, it raises accuracy from 0.513 to 0.834 on 5G-NIDD and from 0.795 to 0.838 on IDS2025. These gains need labelled flows to fit the combiner. Fixed voting rules need no labels, but they are unreliable when most models share the same bias. Majority voting then repeats the common mistake and falls below the best single model.

\textbf{Role of classical models.} The classical models are hard to beat on known attacks. An RF trained on about 300 labelled flows is well above the zero-shot and few-shot LLMs. Adding LLM answers to $k$NN and RF never gives a significant gain over these models alone. The picture changes for attack types that are absent from the labelled data. There, combining RF with LLMs finds attacks that RF misses, at the price of more false alarms.

\textbf{Practical guidance.} For known attacks with labelled traffic, we recommend a classical model. It is accurate, fast and cheap to run. LLMs are most useful as a second detector for attacks that the classical model has not seen. The extra false alarms must be acceptable to the analysts who review them. If LLMs are used on their own, retrieval with one fast model is a sensible starting point. Zero-shot use needs no labels, but its accuracy differs widely between networks, so it should be tested on local traffic first.

\section{Conclusions}
An intrusion detection system must protect a network against many kinds of attack with few false alarms. LLMs offer detection with little training data, but the accuracy of a single LLM depends strongly on the model and the prompt. This makes it hard to choose one configuration in advance. To address this issue, we studied ensembles whose members are LLMs. We built the ENS-LLM-IDS framework and compared more than 20 combination methods. We used five open-weight LLMs in zero-shot, few-shot and retrieval modes on 5G-NIDD and IDS2025. We also compared the ensembles with classical models that use the same labelled flows.

Our experiments revealed several important findings. Stacking helps when the base learners are weak. On 5G-NIDD, it raised zero-shot accuracy from 0.513 to 0.834, while the gains on IDS2025 were much smaller. Simple voting is not reliable, since a majority vote repeats a mistake that most models share. Retrieval is the strongest prompting mode, and no LLM-only ensemble was significantly better than the best single LLM in this mode. More diversity did not always help. Voting across example draws or prompting modes gave no consistent gain, although stacking over bagged example draws did help in a post hoc analysis. Classical models remain strong on known attacks. An RF trained on the validation flows reached 0.984 on 5G-NIDD and 0.941 on IDS2025, and adding LLM outputs to classical models did not significantly improve them. The clearest value of LLMs appeared on unseen attacks, where combining RF with LLM rules recovered attacks that RF missed at the price of more false alarms.

The study also has limitations that point to future work. Each dataset has one test sample of about 1,000 flows from one split, and the validation splits have about 300 flows with very few rare attacks. We studied binary detection only. The system prompt names common attack categories, and the best combined rules for unseen attacks were chosen after inspection. Both points call for a stricter test on fresh flows. Traffic and hosted LLMs change over time, and public datasets may appear in LLM training data. The IDS2025 validation runs were made about ten days after the test runs. The IDS2025 bagging and unseen attack experiments also cover fewer models than the other experiments. Future work should also study attack type classification, locally hosted models, cascades that reduce the number of LLM calls, and methods that we did not test, such as sequential boosting through prompt changes or an LLM as the combiner. In conclusion, a classical model is the better choice when labelled traffic is available and the attacks are known. LLMs are best used as a second detector beside it, for attack types that the labelled data does not cover.

\section*{Back Matter}
\textbf{Author Contributions.} Mustafa Abdallah is the sole author of this work. He carried out the conceptualization, methodology, software, experiments, analysis and writing. He has read and agreed to the published version of the manuscript.

\textbf{Funding.} This research received no external funding.

\textbf{Institutional Review Board Statement.} Not applicable.

\textbf{Informed Consent Statement.} Not applicable.

\textbf{Data Availability Statement.} 5G-NIDD~\cite{nidd} and IDS2025~\cite{ids2025} are available from their providers. Our code, prompts and splits are available at \url{https://github.com/MustafaAbdallah0/ENS-LLM-IDS-Ensembles-of-Large-Language-Models-for-Network-Intrusion-Detection}.

\textbf{Conflicts of Interest.} The author declares no conflict of interest.

\subsection*{Abbreviations}
\begin{tabular}{ll@{\hspace{3em}}ll}
DoS & denial of service & LR & logistic regression\\
DDoS & distributed denial of service & MLP & multilayer perceptron\\
DT & decision tree & NB & naive Bayes\\
FPR & false positive rate & RF & random forest\\
IDS & intrusion detection system & SGD & stochastic gradient descent\\
$k$NN & $k$-nearest neighbors & SVM & support vector machine\\
LLM & large language model & TTP & tactics, techniques and procedures\\
\end{tabular}

\appendix
\section*{Appendix}\addcontentsline{toc}{section}{Appendix}
\section{Ensemble Configurations}\label{app:cfg}
\begin{table}[H]\centering\small
\caption{Settings of the combiners (scikit-learn defaults unless stated). Meta-learner inputs are signed confidences of the base classifiers.}
\begin{tabular}{p{4.2cm}p{11cm}}\toprule Method & Setting\\\midrule
LLM requests & temperature 0, seed 0, up to 200 output tokens (4096 for Qwen3.8)\\
Top-$k$ voting & $k=3$ (and 5, 7 with 15 runs), ranked by validation accuracy\\
Greedy selection & 15 rounds with replacement\\
AdaBoost & 20 rounds over the base outputs\\
Logistic regression & L2, $C=1$, up to 3000 iterations\\
Decision tree & maximum depth 4\\
Random forest meta-learner & 300 trees, at least 3 samples per leaf\\
Gradient boosting & 100 trees of depth 2\\
SVM, kNN, naive Bayes & RBF kernel, $k=7$, Bernoulli\\
MLP & one hidden layer of 16 units, up to 1500 iterations\\
Dynamic selection & model most accurate on the 30 validation flows with the most similar outputs\\
Cascade & keep the RF label if its probability is at least 0.9 for either class, else LLM majority\\
Novelty routing & if the 1-NN distance to the pool exceeds the 99th validation percentile, flag when any LLM flags, else RF\\
Classical references & RF 300 trees (100 for ``all labelled data'') and $k$NN on $\log(1+x)$ standardised features\\\bottomrule
\end{tabular}\end{table}

\section{Prompt Templates}\label{app:prompt}
The system message for IDS2025 is reproduced below.
\begin{quote}\small\ttfamily\raggedright
You are a network intrusion detection system. You receive ONE network flow described by CICFlowMeter features (durations and inter-arrival times are in microseconds; lengths in bytes). Decide whether the flow is BENIGN or an ATTACK (for example DoS/DDoS, port scan, brute force, web attack, botnet, infiltration). Answer with ONLY one JSON object, no other text: \{"label": "BENIGN" or "ATTACK", "confidence": a number between 0 and 1\}
\end{quote}
The message for 5G-NIDD is the same except that it names Argus flow features, with durations and round-trip times in seconds. Each flow is then sent as a user turn that starts with the word Flow and is followed by the features in JSON form. In few-shot and retrieval modes, each labelled example is a user turn followed by an assistant turn with the true label and a confidence of 0.9. Missing 5G-NIDD values are left out of the prompt. The output limit is 200 tokens, or 4096 for Qwen3.8. An answer is read from its last valid JSON object. If none exists, a clear label word is used. When a label is read without a confidence, the confidence is set to 0.7.

The three templates below show how the prompt is built in each mode. Text inside braces that describes a flow is replaced by the real feature names and values.

\medskip\noindent\begin{minipage}{\linewidth}
\textbf{Zero-shot template.} The prompt has no examples.\par\nopagebreak\smallskip
\noindent\fbox{\begin{minipage}{0.96\linewidth}\ttfamily\footnotesize\raggedright\setlength{\parindent}{0pt}
\textbf{[system]} system message shown above\par\smallskip
\textbf{[user]} Flow: \{features of the test flow\}\par\smallskip
\textbf{[model reply]} \{"label": "BENIGN" or "ATTACK", "confidence": number\}\par\smallskip
\end{minipage}}\par
\end{minipage}\par

\medskip\noindent\begin{minipage}{\linewidth}
\textbf{Few-shot template.} The same fixed examples are used for every test flow. There are 12 for 5G-NIDD and 10 for IDS2025.\par\nopagebreak\smallskip
\noindent\fbox{\begin{minipage}{0.96\linewidth}\ttfamily\footnotesize\raggedright\setlength{\parindent}{0pt}
\textbf{[system]} system message shown above\par\smallskip
\textbf{[user]} Flow: \{features of example 1\}\par\smallskip
\textbf{[assistant]} \{"label": "true label of example 1", "confidence": 0.9\}\par\smallskip
\textbf{[user]} Flow: \{features of example 2\}\par\smallskip
\textbf{[assistant]} \{"label": "true label of example 2", "confidence": 0.9\}\par\smallskip
\textit{\ldots{} the remaining fixed examples \ldots}\par\smallskip
\textbf{[user]} Flow: \{features of the test flow\}\par\smallskip
\textbf{[model reply]} \{"label": "BENIGN" or "ATTACK", "confidence": number\}\par\smallskip
\end{minipage}}\par
\end{minipage}\par

\medskip\noindent\begin{minipage}{\linewidth}
\textbf{Retrieval template.} The eight examples are the pool flows nearest to the test flow, so they change from flow to flow. The nearest one comes last.\par\nopagebreak\smallskip
\noindent\fbox{\begin{minipage}{0.96\linewidth}\ttfamily\footnotesize\raggedright\setlength{\parindent}{0pt}
\textbf{[system]} system message shown above\par\smallskip
\textbf{[user]} Flow: \{features of the 8th nearest flow\}\par\smallskip
\textbf{[assistant]} \{"label": "true label of the 8th nearest flow", "confidence": 0.9\}\par\smallskip
\textbf{[user]} Flow: \{features of the 7th nearest flow\}\par\smallskip
\textbf{[assistant]} \{"label": "true label of the 7th nearest flow", "confidence": 0.9\}\par\smallskip
\textit{\ldots{} neighbours 6 to 2 \ldots}\par\smallskip
\textbf{[user]} Flow: \{features of the nearest flow\}\par\smallskip
\textbf{[assistant]} \{"label": "true label of the nearest flow", "confidence": 0.9\}\par\smallskip
\textbf{[user]} Flow: \{features of the test flow\}\par\smallskip
\textbf{[model reply]} \{"label": "BENIGN" or "ATTACK", "confidence": number\}\par\smallskip
\end{minipage}}\par
\end{minipage}\par

\end{document}